\documentclass[acmsmall,screen,nonacm]{acmart}
\renewcommand\footnotetextcopyrightpermission[1]{}

\usepackage{amsmath,amsfonts}
\usepackage{graphicx}
\usepackage{booktabs}
\usepackage{multirow}
\usepackage{array}
\usepackage{tikz}
\usetikzlibrary{positioning}
\newcolumntype{L}[1]{>{\raggedright\arraybackslash}p{#1}}

\newtheorem{proposition}{Proposition}
\theoremstyle{definition}
\newtheorem{definition}{Definition}
\newcounter{floatnote}
\newcommand{\floatnote}{\refstepcounter{floatnote}\emph{Note~\thefloatnote:}}

\newcommand{\clsB}{\textsf{B}}
\newcommand{\clsR}{\textsf{R}}
\newcommand{\clsD}{\textsf{D}}
\newcommand{\clsX}{\textsf{X}}
\newcommand{\clsNA}{\textsf{NA}}
\newcommand{\tauround}{\tau_{\mathrm{round}}}

\begin{document}

\title[An Empirical Study of PDE MR Preservation]{From Continuous PDEs to Floating-Point Solvers: An Empirical Study of Metamorphic Relation Preservation}

\newcommand{\threeaffil}{%
  \affiliation{%
    \institution{School of Computing, University of South China}
    \city{Hengyang}
    \postcode{421001}
    \country{China}
  }%
  \affiliation{%
    \institution{Hunan Engineering Research Center of Software Evaluation and Testing for Intellectual Equipment}
    \city{Hengyang}
    \postcode{421001}
    \country{China}
  }%
  \affiliation{%
    \institution{CNNC Key Laboratory on High Trusted Computing}
    \city{Hengyang}
    \postcode{421001}
    \country{China}
  }%
}

\author{Meng Li}
\authornote{Corresponding author.}
\orcid{0000-0002-1074-1502}
\email{mlemon@usc.edu.cn}
\threeaffil

\author{Jie Liu}
\orcid{0009-0008-1970-8347}
\email{jieliu@usc.edu.cn}
\threeaffil

\author{Shiyu Yan}
\orcid{0000-0001-7626-5185}
\email{yanshiyu@usc.edu.cn}
\threeaffil

\author{Long Ding}
\affiliation{%
  \institution{School of Computing, University of South China}
  \city{Hengyang}
  \postcode{421001}
  \country{China}
}

\begin{abstract}
Metamorphic relations (MRs) derived from symmetries and conservation laws allow testers to check partial differential equation (PDE) solvers without a reference solution. A violation that shrinks under grid refinement can reflect either discretization error or a software defect. How closely should a floating-point solver preserve an MR derived from a continuous equation? We analyze the discrete update and its implementation to predict whether to require agreement to roundoff or accept decay under refinement. Before the primary runs, we committed predictions for 76 candidate MRs on eight PDEBench solvers to a local repository. For the 59 MRs in the double-precision alarm analysis, 27 of the 34 predicted to hold to roundoff did so, and violations decayed for 10 of the 11 predicted to decay. Among equivariance relations alone, outcomes ranged from exact agreement to failure of both checks. Two conservation defects, one in PDEBench and one in \texttt{pyro2}, produced violations that decayed at nearly second order. Both would have passed a refinement check but failed the roundoff check selected by our analysis. Unscaled constants, tolerances and unfinished iterations made prediction less reliable. In single precision, the looser threshold masked some discretization errors, and selecting checks by our predictions was no more accurate than selecting them by MR type. Testers should establish what the discrete scheme preserves before accepting a decaying violation.
\end{abstract}




\maketitle

\section{Introduction}
\label{sec:intro}

Errors in partial differential equation (PDE) solvers can propagate to scientific machine learning datasets~\cite{takamoto2022pdebench} and nuclear engineering surrogate models~\cite{li2026surrogate}. Testing these solvers poses an oracle problem~\cite{barr2015oracle,kanewala2014slr}: closed-form solutions cover only special cases, and manufactured solutions can change the code path under test~\cite{salari2000mms}. Metamorphic testing instead compares runs of the same program~\cite{chen1998mt,segura2016survey,chen2018review}. For PDEs, symmetries and conservation laws yield metamorphic relations (MRs) that link input changes to expected output changes~\cite{chen2002pde,li2022mrhm,zhao2026htgr}.

\emph{How closely should a solver preserve a continuous MR after discretization and floating-point evaluation, and can we predict this before testing?} On the original programs in double precision, requiring agreement to roundoff flagged 26 of 59 non-refinement MRs, ten of which passed a refinement check. Accepting any violation that decays under refinement halved the alarms but would have missed both conservation defects we found.

\begin{figure}[t]
\centering
\includegraphics[width=0.74\linewidth]{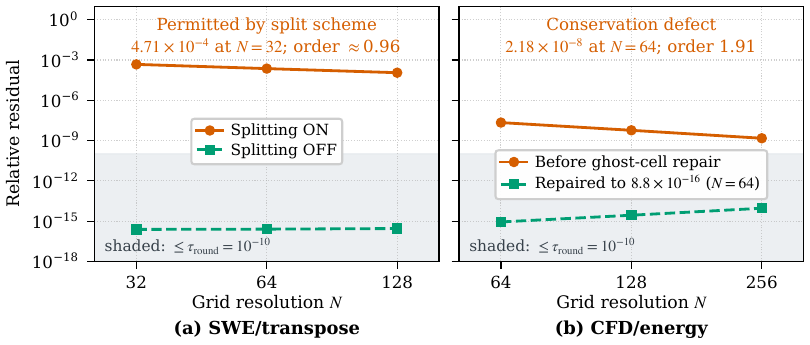}
\caption{Decaying violations in double precision: (a) splitting error and (b) a ghost-cell defect.}
\Description{Two log-log plots. Both original residuals decrease slowly with grid resolution and lie above the roundoff threshold. After an intervention, both fall into the roundoff band.}
\label{fig:motivating}
\end{figure}

Figure~\ref{fig:motivating} shows why. Swapping the axes in a shallow-water solver gave a violation that decayed at order $0.96$, which its split sweeps permit even in exact arithmetic. In a compressible-flow solver, an energy drift of $2.18\times10^{-8}$ decayed at order $1.91$, yet shared fluxes should cancel on every grid~\cite{leveque2002fvm}; restoring two boundary updates reduced it to $8.75\times10^{-16}$.

Methods for deriving MRs~\cite{li2026noether}, analyzing error decay~\cite{roy2005verification} and setting tolerances~\cite{shi2026numoracle} do not tell us which check to use. We therefore distinguish changes to the update itself, such as reversing directional sweeps, from changes that affect only rounding, such as reordering additions~\cite{higham2002accuracy}.

We develop eleven rules for choosing among a roundoff check, a refinement check and manual review. We evaluate them on eight PDEBench solvers, study their effect on fault detection, and test whether they transfer to \texttt{pyro2} and \texttt{py-pde}. Repairs confirmed two conservation defects whose residuals decayed under refinement. We reported both upstream with patches and await confirmation.

\section{Background and motivation}
\label{sec:framework}

\begin{definition}[Metamorphic relation]
Let $P$ be a deterministic program that maps an input $x$ to an output $P(x)$, where $x$ comprises initial and boundary data, parameters, time horizon, and grid. An MR $\rho=(R_I,R_O)$ relates $n\ge 2$ executions of the same program~\cite{chen1998mt,yang2020mrhm}:
\begin{equation}
\label{eq:mr}
 (x_1,\ldots,x_n)\in R_I \quad\Longrightarrow\quad
 (x_1,\ldots,x_n,P(x_1),\ldots,P(x_n))\in R_O.
\end{equation}
The input relation $R_I$ specifies how to generate related inputs; $R_O$ specifies how to compare the outputs. Neither requires the exact solution or a reference solver.
\end{definition}

\paragraph{Conservation across runs}
Checking energy within one run is an assertion; comparing solvers is differential testing. Our 1D compressible-flow MR (Section~\ref{sec:subjects}) instead compares runs that start from the same state on a periodic grid and differ only in final time ($0.04$ or $0.1$). With cell width $\Delta x$, density $\rho_i$, velocity $v_i$, pressure $p_i$ and heat capacity ratio $\gamma$, we compare total energies:
\begin{equation}
\label{eq:energy}
 E(y)=\Delta x\sum_i\left(\frac{p_i}{\gamma-1}+\tfrac12\rho_i\lVert v_i\rVert^2\right),\qquad E(y_{0.04})=E(y_{0.1}).
\end{equation}

\paragraph{From the equation to the computed output}
We distinguish three objects and two sources of error~\cite{leveque2002fvm,roy2005verification,roy2011vv}. In the continuous model $f=O\circ\mathcal S$, with solution map $\mathcal S$ and output extraction $O$, symmetries and conservation laws hold exactly. The discrete scheme $Q_h$ uses mesh spacing $h$ and step $\Delta t$. Its real-arithmetic solution differs from the continuous one by \emph{discretization error}, $O(h^p)$ for a stable, consistent scheme of order $p>0$ and a sufficiently smooth solution. The MR may survive exactly ($\delta_h=0$ for its discrete residual), approximately ($\delta_h=O(h^p)$), or not at all.

\paragraph{When a scheme preserves an MR exactly}
The following propositions assume real arithmetic; we formulated them after the experiments.

\begin{proposition}[Multi-step equivariance]
\label{prop:equiv}
Let $z^m$ and $\hat z^m$ be the full solver states of the runs on inputs $x$ and $Tx$ after $m$ steps, including time and step-size history, with $z^{m+1}=\Phi_m(z^m)$ and $\hat z^{m+1}=\hat\Phi_m(\hat z^m)$, where the updates include boundary treatment and step selection. For compared steps $\mathcal M$, let $Q_h(x)=(O_h(z^m))_{m\in\mathcal M}$ and $Q_h(Tx)=(\hat O_h(\hat z^m))_{m\in\mathcal M}$, and let the expected output transformation $S$ act on each entry. Suppose that state transformations $A_m$ satisfy
\begin{equation}
\label{eq:cond}
\hat z^0=A_0z^0,\quad \hat\Phi_m(A_mz^m)=A_{m+1}\Phi_m(z^m),\quad \hat O_h(A_mz^m)=S(O_h(z^m)),
\end{equation}
the second at every step and the third for $m\in\mathcal M$. Then
\begin{equation}
\label{eq:equiv}
Q_h(Tx)=S\bigl(Q_h(x)\bigr).
\end{equation}
\end{proposition}
\begin{proof}
Initially $\hat z^0=A_0z^0$. If $\hat z^m=A_mz^m$, then $\hat z^{m+1}=\hat\Phi_m(A_mz^m)=A_{m+1}\Phi_m(z^m)=A_{m+1}z^{m+1}$. By induction $\hat z^m=A_mz^m$ at every step, and the observation condition gives~\eqref{eq:equiv}. The conditions are not necessary.
\end{proof}

\begin{proposition}[Conservation across final times]
\label{prop:cons}
On a uniform periodic grid with $N$ cells per direction, let substep $k$ update the cell averages $U_i$ of a conserved quantity on each grid line along one direction by
\begin{equation}
\label{eq:update}
U_i^{k+1}=U_i^{k}-\frac{\Delta t_k}{\Delta x}\bigl(F^k_{i+1/2}-F^k_{i-1/2}\bigr),\quad i=1,\ldots,N,\qquad F^k_{1/2}=F^k_{N+1/2},
\end{equation}
with one flux per shared face, no source and no active floor or clipping. Then two runs from the same initial state, with $K_a$ and $K_b$ substeps to different final times, have equal totals over all cells: $\sum U^{K_a}_{(a)}=\sum U^0=\sum U^{K_b}_{(b)}$.
\end{proposition}
\begin{proof}
On each grid line the fluxes telescope:
\begin{equation}
\label{eq:telescope}
\sum_{i=1}^{N}\bigl(U_i^{k+1}-U_i^{k}\bigr)=-\frac{\Delta t_k}{\Delta x}\sum_{i=1}^{N}\bigl(F^k_{i+1/2}-F^k_{i-1/2}\bigr)=-\frac{\Delta t_k}{\Delta x}\bigl(F^k_{N+1/2}-F^k_{1/2}\bigr)=0.
\end{equation}
Summing over lines and inducting over substeps keeps the initial total in each run, so step sizes need not match.
\end{proof}
If cells $i$ and $i+1$ use different fluxes $F^-_{i+1/2}$ and $F^+_{i+1/2}$ at their common face, the line total changes by $-(\Delta t_k/\Delta x)\sum_i(F^-_{i+1/2}-F^+_{i+1/2})$, which need not vanish. Two defects put the shared flux in~\eqref{eq:update} at risk: stale ghost cells (\texttt{CFD}) and unset boundary-face viscosity coefficients (\texttt{pyro2}). The energy relation also requires output reconstruction: the variables in~\eqref{eq:energy} must return each cell's conserved energy, $p_i/(\gamma-1)+\tfrac12\rho_i\lVert v_i\rVert^2=U^E_i$, without floors or other corrections.

The IEEE~754 program $P$ introduces \emph{roundoff error} (unit roundoff $u\approx 1.1\times 10^{-16}$ in \texttt{fp64}, $6.0\times 10^{-8}$ in \texttt{fp32}). Thus $\delta_h=0$ does not imply bitwise equality. Runs agree bitwise when they perform the same operations on identical floating-point inputs along the same evaluation path under the same deterministic floating-point semantics (precision, rounding mode), up to an exact relabelling such as a permutation. Reordered operations, different branches and fused multiply-add contraction can break bitwise agreement~\cite{higham2002accuracy,stone2020athenapp}. Rounding errors can also accumulate and need not decay under refinement. Exact discrete preservation therefore motivates a roundoff check on every grid but sets neither its threshold nor a convergence order.

\begin{definition}[Preservation classes]
Let $\mathrm{res}$ be the normalized discrepancy between expected and computed outputs and $\tauround$ a precision-dependent roundoff threshold, both formalized in Section~\ref{sec:rules}. By the criteria in Table~\ref{tab:taxonomy}, an MR is \emph{exact}, holds to \emph{roundoff}, is \emph{decaying} under refinement, or fails the applicable checks. We denote these classes \clsB{}, \clsR{}, \clsD{}, and \clsX{}, and call the last \emph{unassured} when it is a prediction.
\end{definition}

\begin{table}[t]
\centering
\caption{MR preservation classes and test criteria.}
\label{tab:taxonomy}
\scriptsize
\setlength{\tabcolsep}{4pt}
\begin{tabular}{@{}llll@{}}
\toprule
Class & Name & Criterion on the observed violation & Check selected by the prediction \\
\midrule
\clsB & exact & Zero on every grid and seed & Roundoff, each grid \\
\clsR & roundoff & Not \clsB; $\mathrm{res}\le\tauround$ on every grid and seed & Roundoff, each grid \\
\clsD & decaying & Median order $\ge 0.5$ (grid self-convergence, or after failing \clsB{} and \clsR) & Refinement order \\
\clsX & unassured & No applicable check passes & None; manual review \\
\clsNA & invalid control & The continuous relation does not hold & Tested with prediction \clsX \\
\bottomrule
\end{tabular}
\par{\scriptsize\floatnote{} Instantiated across grids and seeds in Section~\ref{sec:rules}. For an inequality, zero violation means that the ordering holds; \clsNA{} marks invalid controls before execution.}
\end{table}

\section{Research questions and hypothesis}
\label{sec:questions}
We hypothesize that the scheme and code predict preservation: exact inheritance by the discrete scheme gives exact or roundoff agreement, approximate inheritance gives decay, and loss of the MR gives no assurance. The claim would be refuted if an exact discrete MR were still violated above roundoff after faithful implementation, stable steps and compatible boundary data had been restored. Overlooking a splitting that breaks the discrete MR counts as a prediction error.

\begin{description}
\item[RQ1: Agreement.] How accurate are our predictions compared with those based on MR type?
\item[RQ2: Mismatches.] What causes mismatches, and how do interventions change observed classes?
\item[RQ3: Use.] How does check selection affect alarms and fault detection relative to other policies?
\item[RQ4: Generalization.] Do results transfer across solvers, platforms and applications of the rules?
\end{description}

\begin{figure}[t]
\centering
\begin{tikzpicture}[font=\footnotesize, >=latex,
  box/.style={draw, rounded corners=2pt, align=center, text width=2.8cm, minimum height=1.05cm, inner sep=2pt}]
\node[box] (spec) {\textbf{Specification $f$}\\Equations, initial and boundary data};
\node[box, right=0.38cm of spec] (mr) {\textbf{Derive MRs}\\Algebraic structure, physical constraints};
\node[box, right=0.38cm of mr] (disc) {\textbf{Discretization $Q_h$}\\Predict preservation and select a check};
\node[box, right=0.38cm of disc] (run) {\textbf{Program $P$}\\Compare residuals across runs};
\node[box, below=0.32cm of run] (int) {\textbf{Intervene}\\Vary one suspected cause};
\node[box, left=0.38cm of int, text width=6.12cm] (cause) {\textbf{Assess the evidence}\\Model discrepancy, discretization, roundoff, implementation defect or unresolved cause};
\draw[->] (spec) -- (mr); \draw[->] (mr) -- (disc); \draw[->] (disc) -- (run);
\draw[->] (run) -- (int); \draw[->] (int) -- (cause);
\end{tikzpicture}
\caption{From independent specifications to the diagnosis of MR violations.}
\Description{Flow from an independent specification, to identifying relations from algebraic structure, to analyzing the discrete algorithm with source code as input, to observing the program, to controlled intervention, which either supports a cause or leaves the evidence insufficient.}
\label{fig:process}
\end{figure}
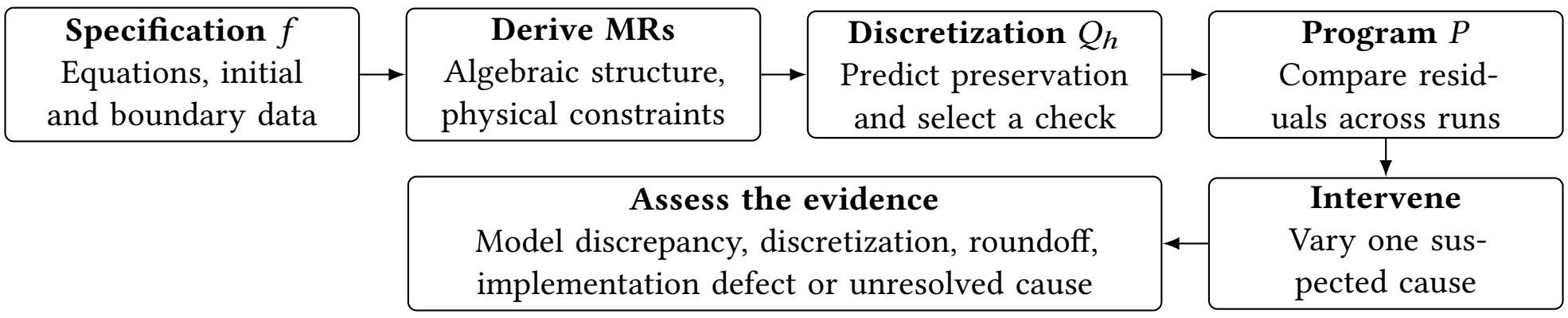

As Figure~\ref{fig:process} shows, the intended workflow derives MRs from an independent mathematical specification, analyzes whether the numerical scheme preserves them, and uses executions and controlled interventions to distinguish causes of violations.

\section{Predicting preservation and selecting a test oracle}
\label{sec:rules}
\begin{figure}[t]
\centering
\includegraphics[width=0.65\linewidth]{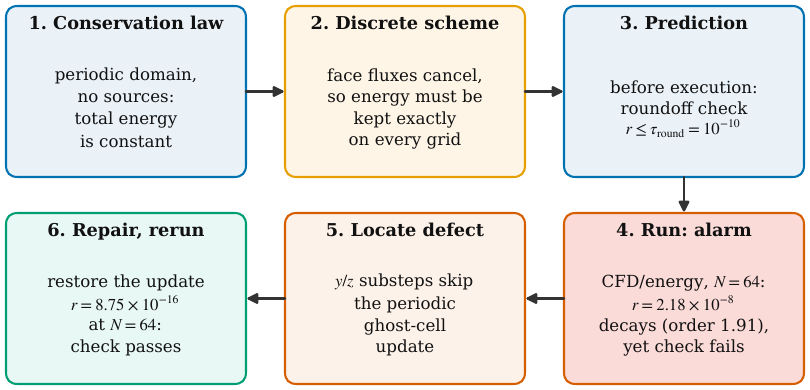}
\caption{Check selection and diagnosis for energy conservation in compressible flow.}
\Description{Six connected boxes: conservation law, discrete scheme with cancelling fluxes, prediction of a roundoff check, alarm during execution, location of missing ghost-cell updates, and a passing check after repair.}
\label{fig:framework}
\end{figure}

Before execution, we predict a class for each MR and precision from the scheme and code, and this class determines the check. The classifier measures preservation independently of the prediction. Figure~\ref{fig:framework} follows one relation through the procedure.

\subsection{Deriving candidate relations}
Meta-patterns are MR templates from prior work~\cite{chen2002pde,yang2020mrhm,li2026noether}. Equivariance, \textsf{EQV}, covers translations, reflections, axis exchanges, rescalings and admissible Galilean boosts. The others are linearity \textsf{LIN} (superposition, affine shifts), restart consistency \textsf{SEM}, time reversibility \textsf{REV}, order preservation \textsf{ORD}, adjoint reciprocity \textsf{ADJ}, cross-run conservation \textsf{INV}, finite domains of dependence \textsf{DEP}, and grid self-convergence \textsf{LIM} between resolutions $N$ and $2N$~\cite{yang2020mrhm}. For each solver, we record the applicable MRs and any gaps in coverage. We allow several equivariance and linearity relations, one conservation relation per conserved quantity, and at most one relation per remaining template.

\subsection{Measuring preservation on finite grids}
We classify MRs by their observed violations using Table~\ref{tab:taxonomy}. For an equality, let $S$ denote the expected output transformation and $y_{1,k}$ and $y_{2,k}$ the source and follow-up outputs at frame $k$. The normalized residual is
\begin{equation}
\label{eq:res}
\mathrm{res}(y_1, y_2) \;=\; \max_{k} \frac{\mathrm{mean}\big|S(y_{1,k}) - y_{2,k}\big|}{\max\big(\mathrm{mean}|S(y_{1,k})|,\, 10^{-30}\big)}.
\end{equation}
Equation~\eqref{eq:res} takes the maximum over all saved frames, except for the 23 relations that compare a single end state, such as restart, cross-run conservation and time reversal.
For order-preservation inequalities $y_{\mathrm{low}} \le y_{\mathrm{high}}$, we replace $|S(y_{1,k}) - y_{2,k}|$ with the pointwise violation $\max(0,\, y_{\mathrm{low},k} - y_{\mathrm{high},k})$.
For grid self-convergence, we average the fine-grid values over each corresponding coarse cell before comparing outputs.

Let $r(N)$ be the residual for one seed at three grid resolutions $N_1<N_2<N_3$. A non-refinement MR is exact if its violation is zero on all grids and seeds, and otherwise roundoff if all residuals are at most $\tauround$. For remaining MRs and grid self-convergence, we use the observed order $\log_2(r(N_2)/r(N_3))$ per seed, assigning $+\infty$ if $r(N_3)=0$, including $0/0$, and $-\infty$ if only $r(N_2)=0$; a median order of at least $0.5$ makes the MR decaying. These classes describe the sampled grids; asymptotic behavior requires analyzing $Q_h$. The thresholds, $10^{-10}$ in \texttt{fp64} and $10^{-4}$ in \texttt{fp32}, are empirical and shared across solvers, unlike kernel-specific bounds~\cite{shi2026numoracle}. The procedure assumes that $\tauround$ lies below the scheme's discretization error; otherwise the checks cannot distinguish the cases.

\subsection{Prediction rules}
The discrete scheme determines which relations should hold; the code shows how it is realized. Deliberate safeguards, such as a CFL guard, belong to the scheme and can weaken a prediction, so errors inside them can go undetected (Section~\ref{sec:rq3}). By contrast, a required operation that the code omits does not weaken the prediction; we retain the check and investigate.

Table~\ref{tab:rules_summary} lists 11 rules covering arithmetic, time stepping, and specific schemes. They are heuristics, not theorems; we added the propositions after the experiments as explanations. In the table, \texttt{atol} and \texttt{rtol} are ordinary differential equation tolerances, $\Delta t_0$ is the initial step, and MUSCL reconstruction uses monotonized central (MC) or Van Leer limiters. The rules guide classification before execution; when several apply, the weakest class governs, in the order exact, roundoff, decaying, unassured. Because several rules refer to PDEBench features, PDEBench scores reflect access to the code. Clarifications and external-solver refinements made after execution are documented in Sections~\ref{sec:design}, \ref{sec:rq2}, and Appendix~\ref{app:catalog}.

\begin{table}[t]
\centering
\caption{Prediction accuracy by rule on PDEBench.}
\label{tab:rules_summary}
\scriptsize
\setlength{\tabcolsep}{2.6pt}
\begin{tabular}{@{}lp{2.2cm}p{4.1cm}lccp{2.8cm}@{}}
\toprule
Rule & Mechanism & Condition in the solver & Class & \texttt{fp64} & \texttt{fp32} & Scope and exceptions \\
\midrule
\textsf{R1} & Permutation equivariance & Index or variable permutation with identical cell updates & \clsB/\clsR & 11/15 & 10/12 & \clsR{} if order or fusion differs \\
\textsf{R2} & Dyadic scaling & Power-of-two scaling of homogeneous operations & \clsB & 4/4 & 3/3 & normal, finite values \\
\textsf{R3} & Dimensionful guards & $+10^{-8}$ CFL guard, floors, ODE \texttt{atol}, $\Delta t_0$ & \clsX/\clsD/\clsB & 4/10 & 7/9 & \clsD{} if $O(h)$ $\Delta t_0$; \clsB{} if rounded away \\
\textsf{R4} & Conservative flux form & Telescoping flux differences on periodic grids & \clsR/\clsX & 4/6 & 5/5 & sources or floors break it \\
\textsf{R5} & Output times & Steps cut to save output; clock drift & \clsR/\clsD/\clsX & 6/7 & 3/4 & \clsD{} if $\Delta t_0$ resets; loose \texttt{rtol} \\
\textsf{R6} & Adaptive norm control & Norm-based controller in \texttt{solve\_ivp} & \clsR/\clsX & 0/2 & --- & needs stable steps \\
\textsf{R7} & Pseudo-time iteration & Fixed-$T$ marching without convergence check & \clsX & 3/3 & 0/3 & initial-state independence \\
\textsf{R8} & Refinement or locality & Convergent family (\textsf{LIM}); finite speed (\textsf{DEP}) & \clsD & 9/9 & 4/6 & differences or leakage \\
\textsf{R9} & Monotone CFL updates & Monotone updates within the CFL bound & \clsB & 2/3 & 2/2 & comparison principle \\
\textsf{R10} & Slope limiters & Homogeneous odd MUSCL limiters (MC, Van Leer) & \clsD & 4/5 & 2/5 & \textsf{LIN}/\textsf{REV}/\textsf{ADJ}/\textsf{ORD} \\
\textsf{R11} & Numerical viscosity & Upwind dissipation depends on $|u|$~\cite{robertson2010galilean} & \clsD & 3/3 & 2/3 & velocity boosts \\
--- & Invalid controls & Continuous relation does not hold & \clsX & 9/9 & 6/6 & \\
\bottomrule
\end{tabular}
\par{\scriptsize\floatnote{} Rules cover arithmetic (1--3), updates and execution (4--7), and specific schemes (8--11); protocol IDs are mapped in Appendix~\ref{app:catalog}. Match rates (hits/total) are from Section~\ref{sec:rq1}; controls include invalid MRs and the viscosity-law probe (Section~\ref{sec:subjects}).}
\end{table}

\subsection{Selecting the check}
An exact or roundoff prediction selects a roundoff check on each grid. A decaying prediction selects a refinement check, which passes on roundoff agreement or a median order of at least $0.5$. Unassured MRs count toward prediction accuracy but are not checked, so we report the number of checked MRs with every alarm rate.

\section{Experimental design}
\label{sec:design}
\subsection{Solvers and specifications}
\label{sec:subjects}

Table~\ref{tab:subjects} lists eight PDEBench solvers~\cite{takamoto2022pdebench}, separating the specification printed in Appendix~D of that paper from the configuration and algorithm we ran. We excluded incompressible Navier--Stokes (legacy PhiFlow unavailable under Python 3.11), the costlier 2D and 3D compressible solvers sharing the 1D kernel, and analytical scripts. For Darcy flow, a $\tanh$-smoothed permeability $a\in[0.1,1]$ replaces the binary random input to test refinement on smooth data. For diffusion--sorption, outermost cell centers lie $\Delta x/2$ from the boundaries.

\begin{table}[tp]
\centering
\caption{PDEBench equations, test configurations and numerical schemes.}
\label{tab:subjects}
\scriptsize
\setlength{\tabcolsep}{2pt}
\begin{tabular}{@{}lL{1.65cm}L{3.65cm}L{1.85cm}L{1.85cm}L{1.9cm}l@{}}
\toprule
ID & Equation and source & Continuous model & Constraints & Test settings & Scheme & Grids \\
\midrule
\texttt{ADV} & 1D linear advection; D.1 & $u_t+\beta u_x=0$ & constant $\beta$; periodic on $(0,1)$ & $\beta=0.4$, $T=0.625$ & MUSCL (MC), upwind, 2-stage; $+10^{-8}$ guard & 64/128/256 \\
\addlinespace[1.5pt]
\texttt{BUR} & 1D viscous Burgers; D.3 & $u_t+(u^2/2)_x=(\nu/\pi)u_{xx}$ & constant $\nu$; periodic on $(0,1)$ & $\nu=0.004$ (code: $\epsilon$), $T=0.125$ & MUSCL (MC), central diffusion; $+10^{-8}$ & 64/128/256 \\
\addlinespace[1.5pt]
\texttt{RD} & 1D Fisher-type diffusion--reaction; D.2 & $u_t=\nu u_{xx}+\rho u(1-u)$ & periodic; initial $u$ normalized to $[0,1]$ & $\nu=0.5$, $\rho=1$, $T=0.05$ & exact logistic, 2-stage central; $+10^{-8}$ & 64/128/256 \\
\addlinespace[1.5pt]
\texttt{CFD} & 1D compressible Navier--Stokes; D.5, (16) & $\rho_t+\nabla\!\cdot(\rho v)=0$,\newline $\rho(v_t+v\cdot\nabla v)=-\nabla p+\eta\Delta v+(\zeta+\eta/3)\nabla(\nabla\!\cdot v)$,\newline $\partial_t[\varepsilon+\rho|v|^2/2]+\nabla\!\cdot[(\varepsilon+p+\rho|v|^2/2)v-v\cdot\sigma']=0$ & $\varepsilon=p/(\Gamma-1)$, $\Gamma=5/3$; constant $\eta,\zeta$; periodic$^a$; $\rho,p>0^*$ & periodic on $(-1,1)$, $\eta=\zeta=0.01$, $T=0.1$ & MUSCL, HLLC, explicit viscous substeps with $\eta\rho$; $+10^{-8}$ & 64/128/256 \\
\addlinespace[1.5pt]
\texttt{DAR} & 2D Darcy flow; D.4 & $-\nabla\!\cdot(a\nabla u)=\beta$; solved as $u_t-\nabla\!\cdot(a\nabla u)=\beta$ to steady state & $u=0$ on the boundary; $a>0^*$ & $\beta=1$, $T=2$, smooth $a$, random $u_0$ & explicit pseudo-time; no convergence test & 32/64/128 \\
\addlinespace[1.5pt]
\texttt{DR2} & 2D FitzHugh--Nagumo; D.9 & $u_t=D_u\Delta u+u-u^3-k-v$,\newline $v_t=D_v\Delta v+u-v$ & no-flux Neumann on $(-1,1)^2$ & $D_u=0.001$, $D_v=k=0.005$, $T=1$, cosine modes & FVM, SciPy \texttt{RK45}, \texttt{rtol}$=10^{-3}$ & 32/64/128 \\
\addlinespace[1.5pt]
\texttt{SOR} & 1D diffusion--sorption; D.8 & $u_t=(D/R(u))u_{xx}$,\newline $R=1+\frac{1-\phi}{\phi}\rho_s k n_f u^{n_f-1}$ & $u(0)=1$, $u(1)=Du_x(1)$; $u\ge0^*$ & $D=5{\times}10^{-4}$, $T=500$, uniform $u_0$; code: $u+10^{-6}$ in $R$, negative flux sign & FVM, SciPy \texttt{RK45} & 64/128/256 \\
\addlinespace[1.5pt]
\texttt{SWE} & 2D shallow-water dam break; D.7 & $h_t+(hu)_x+(hv)_y=0$,\newline $(hu)_t+(hu^2+gh^2/2)_x+(huv)_y=-ghb_x$,\newline $(hv)_t+(huv)_x+(hv^2+gh^2/2)_y=-ghb_y$ & square $[-2.5,2.5]^2$, circular step; $h>0^*$ & $b$ flat, $g=1$, $T=0.5$, Gaussian bump; outflow & PyClaw Roe, entropy fix, MC, split sweeps & 32/64/128 \\
\bottomrule
\end{tabular}
\par{\scriptsize\floatnote{} $^*$Physical assumptions. $^a$We use the periodic case of D.5. D.1--D.9 refer to PDEBench~\cite{takamoto2022pdebench}. Its Section~3.2 specifies Neumann boundaries for shallow water; D.7 leaves the bed unspecified. The last three columns describe our runs.}
\end{table}

\paragraph{Scope of candidate relations}
The 76 candidates comprise 55 equalities and five inequalities for specified models, eight grid-refinement relations for families of discretizations and eight invalid controls (Appendix~\ref{app:catalog}). We ran all 76 in double precision and 58 on the five JAX solvers in single precision. Of the 60 model relations, 59 entered the alarm analysis; we assessed the published viscosity law separately.

\paragraph{Specifications used for testing}
Table~\ref{tab:levels} distinguishes the intended model from the algorithm and its implementation.

\begin{table}[t]
\centering
\caption{Evidence for MR derivation, preservation and diagnosis.}
\label{tab:levels}
\scriptsize
\begin{tabular}{@{}L{2.6cm}L{5.0cm}L{5.0cm}@{}}
\toprule
Level & Evidence & Question \\
\midrule
Specification $f$ & PDEBench Appendix~D and the laws it states & Which relations follow, under which premises? \\
Discrete algorithm $Q_h$ & Numerical analysis~\cite{leveque2002fvm}; the scheme choices are read from source & Is each relation preserved exactly, approximately or not? \\
Program $P$ & Executions and controlled interventions & Which class is observed, and is a cause supported? \\
\bottomrule
\end{tabular}
\end{table}

\paragraph{Viscosity law and scaling}
In PDEBench Eq.~(16b), the longitudinal viscous term is $\kappa v_{xx}$, with $\kappa=\zeta+4\eta/3$. Doubling $\rho,p$ at fixed velocity doubles inertia and the pressure gradient; doubling both dynamic viscosities $\eta,\zeta$ as well doubles the stresses and every energy term. The code instead multiplies viscous fluxes by face-averaged density, so the stresses double with both coefficients held fixed. The two scalings therefore test different models.

\paragraph{Sorption boundary sign}
For a hypothetical steady profile $u=1+ax$, the published $u(1)=Du_x(1)$ gives $u(1)=-D/(1-D)<0$ for $0<D<1$, outside the concentration domain. The code sets the ghost value to $D(u_{N-1}-u_N)/\Delta x$ from the last two interior cells, approximating the opposite sign, for which $u(1)=D/(1+D)$. Neither discrepancy alone establishes a defect.

\subsection{Study protocol}
Before execution, we inferred the models from the code, compared them with the PDEBench paper, and committed the candidates, rules, predictions per precision and thresholds to a local repository without external registration. The harness and classifier were committed with the results; the classifier checks the protocol digest. We later audited the candidates against the published specifications. This retrospective check cannot remove bias in candidate selection. We clarified the adaptive norm-control rule without changing predictions (Appendix~\ref{app:catalog}). Baselines, solver-level tests, the fault study and interventions were designed after inspecting the primary results. We froze the revised rules before the external studies.

Earlier studies had touched six of the MRs, two of which are marked as prior knowledge in the protocol. Section~\ref{sec:rq1} reports scores both with and without them.

\subsection{Implementation and execution environment}
We ran PDEBench in an isolated Ubuntu 22.04 \texttt{x86\_64} container (Python 3.11.18, JAX 0.4.38; versions in the archive). We updated one obsolete JAX indexing call in memory. Each worker used one logical CPU and precision, with smooth deterministic inputs on three grids and three seeds.

\paragraph{Use of generative AI}
The authors posed the questions and hypothesis, based MR identification on equation structure and physical constraints, and selected the solvers, metrics and design. In an in-house agent development environment, Claude Opus 5.6, Claude Sonnet 5.6 and GPT-6.3 Astra derived candidate MRs, drafted rules and predictions, set up the environment, wrote test and analysis code, ran experiments and analyzed results, including the ghost-cell defect. For RQ4, Astra, Opus and Gemini 4 Neon independently applied the rules to shared AI-drafted summaries. Astra and Opus separately implemented explicit Euler for the 1D heat equation. After execution, Opus and Sonnet helped draft and check derivations; Sonnet and Astra helped with the specification audit, subset analyses and scaling tests. AI also helped with figures and archiving code and data. After the main experiments, the authors reviewed rules, predictions and results, reran reproduction scripts and verified both defects in the code.
\subsection{Comparisons and metrics}
\emph{Type-based selection} predicts unassured for invalid controls, decaying for grid refinement and roundoff otherwise. It coincides with ``All roundoff'' on the 59 alarm-analysis MRs (Section~\ref{sec:rq3}). We merge exact and roundoff in the main comparison because both select the same check and the baseline does not predict exact. The \emph{type-only ceiling} assigns each template and the invalid-control group their most frequent \emph{observed} class, an upper bound unavailable before execution. We report match fractions, Cohen's $\kappa$, exact two-sided McNemar tests and, to account for shared code, solver-level permutation tests ($2^8$ assignments in \texttt{fp64}, $2^5$ in \texttt{fp32}). All $p$-values are exploratory.

\subsection{Fault study and follow-up studies}
For RQ3, we tested the original ghost-cell defect and 11 constructed faults in ADV, BUR, DR2, CFD, RD and SWE. For each fault we ran every applicable MR from the 59 on three grids and three seeds. We compared roundoff checks, a relaxed threshold, filtering by success on a trusted baseline and selection by predicted class. After inspecting results, we added a policy that accepts either agreement to roundoff or decay of median order at least $0.5$. We report alarms per checked MR on original programs. On faulty versions, any failure is a \emph{raw alarm}; a \emph{clean detection} also requires that the same check pass on a control.

For RQ4, we committed predictions from the refined rules before testing 14 \texttt{fp64} MRs on the unmodified \texttt{pyro-hydro 4.5.1} linear advection and compressible Euler solvers with periodic boundaries, $N\in\{16,32,64\}$, and $\tauround=10^{-11}$~\cite{harpole2019pyro}. We reran all PDEBench and \texttt{pyro2} instances on macOS arm64 with the original predictions. After the three language models had submitted their predictions, we tested 18 MRs on the heat and Allen--Cahn equations in \texttt{py-pde} 0.42.0. We also tested the nine heat-equation MRs on the two independent implementations.

\section{Results and analysis}
\label{sec:results}
All 1,206 primary instances returned finite values without exceptions. Repeat runs agreed bitwise in 117/117 pairs, and intermediate-frame checks matched direct runs in 81/81 cases. All invalid controls failed their checks in both precisions.

\subsection{RQ1: Agreement between predictions and observations}
\label{sec:rq1}

\paragraph{Predicted classes}
Table~\ref{tab:regularities} groups the 59 alarm-analysis MRs by predicted class. In \texttt{fp64}, 27 of the 34 relations predicted to hold to roundoff did so on every grid, and 10 of the 11 predicted to decay did so. The third group, predicted unassured, only prompts manual review; 8 of its 14 relations failed both checks. In \texttt{fp32}, all 33 relations of the first group held, but the looser threshold and stalled iterations changed most outcomes in the other two.

\begin{table}[t]
\centering
\caption{Prediction accuracy by preservation class and precision.}
\label{tab:regularities}
\scriptsize
\setlength{\tabcolsep}{3pt}
\begin{tabular}{@{}p{3.5cm}p{2.5cm}ccp{4.7cm}@{}}
\toprule
Prediction from the scheme and code & How it could fail & \texttt{fp64} & \texttt{fp32} & \texttt{fp64} exceptions and interventions \\
\midrule
Predicted: the update satisfies the MR (roundoff on every grid) & A violation above $\tauround$ that persists after its cause is removed & 27/34 & 33/33 & Premise/code departures (all 6 restored): unstable \texttt{RK45} steps (3), power function (1), input tail (1), ghost-cell defect (1); prediction error (1): split sweeps (restored when unsplit) \\
Predicted: the update satisfies it up to discretization error (decay) & No decay under refinement & 10/11 & 4/9 & Physical viscosity prevents any violation (1) \\
Unassured: an unscaled constant, tolerance or unfinished iteration (review by hand) & Not falsifiable & 8/14 & 0/5 & Effect below threshold (5), decay caused by the ghost-cell defect (1) \\
\bottomrule
\end{tabular}
\par{\scriptsize\floatnote{} Grouping and exception interventions were designed after the results. Excludes invalid controls, grid-refinement MRs, and the paper's viscosity-law MR; the first \texttt{fp32} group includes seven MRs whose guard rounds away.}
\end{table}

\paragraph{MR type does not separate the cases}
The 33 valid equivariance relations span all four classes: 9 exact, 10 roundoff, 6 decaying, and 8 failing. Within advection alone, translation is exact, reflection holds to roundoff, a Galilean boost decays and velocity--time scaling fails. Table~\ref{tab:baselines} compares our predictions with type-based selection and with the type-only ceiling. With exact and roundoff merged, our predictions matched 62/76 observations in \texttt{fp64}, against 49/76 for type-based selection and at most 52/76 for any type-only prediction. With all four classes kept apart, our predictions matched 59/76 in \texttt{fp64}, against 35/76 for type-based selection and a ceiling of 41/76, and 44/58 in \texttt{fp32}, against a ceiling of 40/58. Evidence for an advantage over type-based selection depends on the distinction between exact and roundoff. In \texttt{fp64}, solver-level permutation tests give $p=0.258$ for the merged classes and $p=0.031$ for all four. In \texttt{fp32}, the merged classes show no lead at all: 47/58 against 50/58 and a ceiling of 51/58.

\begin{table}[t]
\centering
\caption{Prediction accuracy using the scheme and code versus MR type alone.}
\label{tab:baselines}
\scriptsize
\begin{tabular}{@{}lccccc@{}}
\toprule
Setting & Ours (Acc / $\kappa$) & Type-based (Acc / $\kappa$) & McNemar $p$ & Solver-level $p$ & Type-only ceiling \\
\midrule
\texttt{fp64} ($n=76$) & \textbf{62/76} (81.6\% / .72) & 49/76 (64.5\% / .41) & $0.0146$ & $0.258$ & 52/76 (68.4\%) \\
\texttt{fp32} ($n=58$) & 47/58 (81.0\% / .64) & 50/58 (86.2\% / .65) & $0.581$ & $0.500$ & \textbf{51/58} (87.9\%) \\
\bottomrule
\end{tabular}
\par{\scriptsize\floatnote{} Exact and roundoff form one class. $p$-values compare our predictions with type-based selection; the type-only ceiling is computed post-hoc from observed classes.}
\end{table}

\paragraph{Where inspecting the solver helps}
Our predictions and type-based selection implied different checks for 26 MRs in \texttt{fp64}; observations supported ours for 19, the type-based check for 6, and neither for one. Gains came from limiters, upwind viscosity, initial steps, domains of dependence, unscaled constants, pseudo-time iteration and tolerances. Type-based selection did better when a guard's effect stayed below the threshold or no order violation appeared; four of its eight \texttt{fp32} wins were discretization errors hidden by the looser threshold. Appendix~\ref{app:catalog} gives the confusion matrices.

\paragraph{Thresholds and subsets}
For $\tauround$ between $10^{-14}$ and $10^{-8}$, \texttt{fp64} accuracy stayed between 58/76 and 60/76, and order thresholds of $0.3$--$0.7$ changed at most one class. Precision matters mainly through the threshold. Reclassifying the \texttt{fp32} residuals with $10^{-10}$ gives 38 merged matches for our predictions against 29 for type-based selection, instead of 47 against 50. This threshold lies below \texttt{fp32} resolution and is only diagnostic. Excluding all six MRs touched by earlier studies left 55/70 matches in \texttt{fp64} and 38/52 in \texttt{fp32}. Dropping the invalid controls left 51/68 and 39/53.

\paragraph{Answer to RQ1}
Unlike MR type, the scheme and code mostly separated roundoff from decay in \texttt{fp64} (27/34 and 10/11 matches). Predictions involving constants or tolerances were weaker (8/14).

\subsection{RQ2: Causes of mismatches and intervention outcomes}
\label{sec:rq2}

Table~\ref{tab:mispred_summary} summarizes the 17 mismatches in \texttt{fp64}; Appendix~\ref{app:catalog} lists all 31 mismatches in both precisions with their causes. Interventions cover three grids and three seeds and were designed post hoc.

\begin{table}[t]
\centering
\caption{Causes of the 17 prediction mismatches in double precision.}
\label{tab:mispred_summary}
\scriptsize
\begin{tabular}{@{}p{4.3cm}cp{4.0cm}p{3.6cm}@{}}
\toprule
Cause & Count & MRs & What a tester should do \\
\midrule
Ghost-cell defect & 2 & \texttt{CFD/energy}, \texttt{CFD/len} & Report and repair \\
Adaptive steps beyond the stability limit & 3 & \texttt{DR2/reflect}, \texttt{DR2/transpose}, \texttt{SOR/order} & Tighten steps, then recheck \\
Permitted by the scheme, missed by the rule (splitting) & 1 & \texttt{SWE/transpose} & Check by refinement \\
Library function or input outside a premise & 2 & \texttt{DR2/odd}, \texttt{SWE/mass} & Fix the call or change the input \\
Effect of a constant below the threshold & 5 & time and length scalings in \texttt{BUR}, \texttt{RD}, \texttt{CFD} & A roundoff check is usable \\
No violation at all (predicted weaker) & 4 & \texttt{restart}, \texttt{reflect}, \texttt{order} & Stricter check also passes \\
\bottomrule
\end{tabular}
\end{table}

\paragraph{Energy conservation: a defect}
By Proposition~\ref{prop:cons}, energy fluxes should cancel on every grid. Investigating this mismatch exposed a defect. Mass and momentum stayed within roundoff, while the energy and length-scaling residuals decayed. The viscous update shared by the 1D, 2D and 3D solvers refreshed periodic ghost cells before the $x$ substep but not before the $y$ and $z$ substeps, so even in 1D they read stale values. After both updates were restored, energy drift on the finer grids was at most $9.19\times 10^{-15}$ and the length-scaling residual at most $1.24\times10^{-13}$. Removing the time-step guard as well reduced only the length-scaling residual to zero. Before repair, both residuals were two to four orders below the estimated discretization error, so a refinement check could not reveal the lost conservation.

\paragraph{Axis exchange: permitted by the scheme}
In the shallow-water solver, reflection held to roundoff, but axis exchange decayed at order $0.96$. PyClaw's 2D Godunov scheme applies an $x$ sweep $L_x$, then a $y$ sweep $L_y$.
\begin{proposition}[Axis exchange under split sweeps]
\label{prop:split}
On a square grid with $\Delta x=\Delta y$, let $\Pi$ transpose the grid and swap the momentum components, $(\Pi z)_{ij}=(H,Hv,Hu)_{ji}$ for $z=(H,Hu,Hv)$ with depth $H$. Suppose that at every matched step $m$ both runs use the same step size and that the directional updates, including boundary treatment, satisfy $\Pi L_{x,m}=L_{y,m}\Pi$ and $\Pi L_{y,m}=L_{x,m}\Pi$. Then for every state $z$, omitting the common subscript $m$,
\begin{equation}
\label{eq:split}
L_yL_x(\Pi z)-\Pi L_yL_x(z)=\Pi L_xL_y(z)-\Pi L_yL_x(z).
\end{equation}
\end{proposition}
\begin{proof}
Compatibility gives $L_yL_x(\Pi z)=L_y\Pi L_y(z)=\Pi L_xL_y(z)$; subtract $\Pi L_yL_x(z)$. By induction, the follow-up state is $\Pi w^m$ with $w^0=z$, $w^m=L_{x,m}L_{y,m}w^{m-1}$.
\end{proof}
Exchange thus reverses the sweeps, as noted in Athena~\cite{stone2008athena}. Splitting permits a violation but does not force one or fix its order, and agreement in depth $H$ at saved times would not establish equal full states or commuting sweeps. The observed order is consistent with first-order splitting error on smooth solutions.

Table~\ref{tab:evidence} traces five relations and states the limits of each attribution.

\begin{table}[t]
\centering
\caption{Derivations, residuals and diagnoses for five MRs in double precision.}
\label{tab:evidence}
\scriptsize
\setlength{\tabcolsep}{2.5pt}
\begin{tabular}{@{}L{1.9cm}L{3.0cm}L{2.5cm}L{2.5cm}L{2.9cm}@{}}
\toprule
MR & Derivation from the model & Discrete expectation & Observed & Limit of attribution \\
\midrule
\texttt{CFD/energy} & Integrating (16c) over a periodic domain cancels all fluxes & Roundoff (Proposition~\ref{prop:cons}) & At $N=64$, $2.18\times10^{-8}$; repaired $8.75\times10^{-16}$ & Stale ghost cells in the tested 1D setup; upstream confirmation pending \\
\addlinespace[1.5pt]
\texttt{SWE/transpose} & With flat $b$ and matching square boundaries, (20) is invariant under $(x,u)\leftrightarrow(y,v)$ & Split sweeps can break symmetry (Proposition~\ref{prop:split}) & $4.71\times10^{-4}$; unsplit $<2.83\times10^{-16}$ & Splitting, not a defect; only depth at saved times compared \\
\addlinespace[1.5pt]
\texttt{CFD/rho\_p\_doc} & Constant $\eta$: scale $\rho,p,\eta,\zeta$ & Unassured: program uses $\eta\rho$ & $1.86\times10^{-3}$ & Paper--code model difference, not a defect finding \\
\addlinespace[1.5pt]
\texttt{CFD/rho\_p\_code} & Flux $\propto\eta\rho$ (model read from code): scale $\rho,p$ only & Exact dyadic scaling & $0$ & Agrees with the implementation; does not validate the specification \\
\addlinespace[1.5pt]
\texttt{SOR/order} & Comparison for compatible positive classical solutions & Order preserved by monotone updates & $5.25\times10^{-5}$ at $N=256$; $0$ with capped steps & Step control; the relation does not test the boundary sign \\
\bottomrule
\end{tabular}
\end{table}

\begin{figure}[t]
\centering
\includegraphics[width=0.74\linewidth]{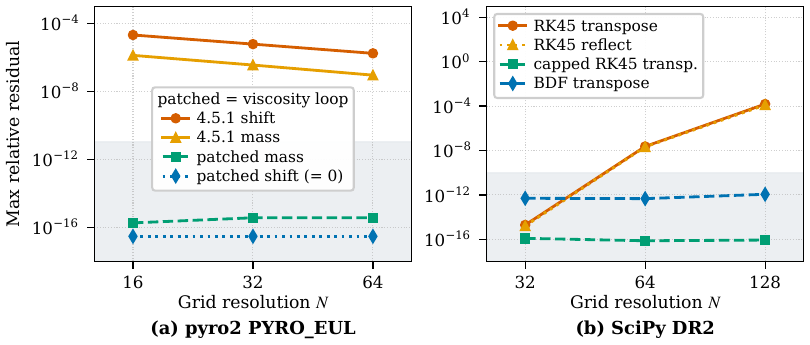}
\caption{Targeted interventions in double precision: (a) repairing the artificial-viscosity loop in \texttt{pyro2}, and (b) stabilizing time steps in the diffusion--reaction solver.}
\Description{Two log-log plots. Repairing the pyro2 loop lowers both residuals into the roundoff band. Capping the step or using an implicit integrator keeps the diffusion-reaction residuals in the band while default residuals grow with resolution.}
\label{fig:mechanisms}
\par{\scriptsize\floatnote{} Shaded bands mark residuals at or below $\tauround$. The repaired translation residual in (a) is exactly zero and is plotted at $3\times10^{-17}$.}
\end{figure}

\paragraph{Step stability in SciPy}
\texttt{RK45} is stable on the negative real axis only up to $|\lambda|\Delta t=3.31$, where $\Delta t$ is the step size and $\lambda$ is the stiffest eigenvalue. In the 2D diffusion--reaction solver, accepted steps reached $6.6$, $27.6$ and $108$ on the three grids and amplified the roundoff from permuting the grid: reflection and axis exchange held to roundoff only at $N=32$ and reached $1.53\times 10^{-4}$ at $N=128$. Capping $|\lambda|\Delta t$ at $2$ reduced both to at most $1.22\times 10^{-16}$, and implicit backward differentiation, \texttt{BDF}, reduced them to at most $1.13\times 10^{-12}$, as shown in Figure~\ref{fig:mechanisms}b. The original adaptive-step rule omitted stability, which is why we reworded it. In diffusion--sorption, the order relation failed only at $N=256$; the same cap or tighter tolerances removed the violation. Explicit \texttt{RK45} is non-monotone, so both the adaptive-step and monotone-update rules need stable steps~\cite{ranocha2022stepsize}.

\paragraph{Guards, library functions and inputs}
The guard rule predicts no assurance whenever a constant changes relative size, but ignores how far the change propagates. The $10^{-8}$ guard shortens each step by a relative $10^{-8}/|c|$ for characteristic wave speed $|c|$. In the Burgers, reaction--diffusion, and compressible-flow solvers, a shortened last step still reaches each output time, so five residuals stayed between $10^{-14}$ and $9\times10^{-12}$ and became zero without the guard. In linear advection, the guard leaves a remainder of $3.1\times10^{-9}$, which the code skips, so the output lags; taking that step cut the residual from $1.23\times10^{-8}$ to $6.1\times10^{-11}$. In the odd-symmetry relation of diffusion--reaction, NumPy's \texttt{u**3} was not exactly odd on this host, and unstable steps amplified the last-bit differences to $9.48\times10^{-10}$; with \texttt{u*u*u} the residual was zero. The shallow-water mass relation failed because our Gaussian profile has a tail at the outflow boundary; a compact column cut the largest residual from $6.02\times10^{-8}$ to $1.41\times10^{-16}$.

\paragraph{Zero violations}
Four MRs were exact in both precisions although predicted weaker. Reflection in Burgers and reaction--diffusion only negates or swaps operands of single differences, which IEEE arithmetic rounds symmetrically. Physical viscosity masks the limiter in the Burgers order relation (with $\epsilon=0$, violations reached $1.34\times10^{-7}$). In advection restart, clock rounding can change only the skipped remainder step.

\paragraph{Single precision}
The other single-precision mismatches reflect the threshold or the arithmetic. Three advection and compressible-flow relations have nearly the same residuals in both precisions but lie below the \texttt{fp32} threshold, and dependence-region leakage falls below single-precision roundoff. In reaction--diffusion refinement, accumulated roundoff halts the decay. In Darcy flow, pseudo-time updates below half a unit in the last place no longer change the solution. Two relations became ``decaying'' only through $0/0$ orders; excluding them post hoc leaves 44/56 matches.

\paragraph{Documentation and code}
The restart relations of both SciPy solvers reached $5.87\times 10^{-4}$, exceeding the documented tolerance of $10^{-6}$ because the code calls \texttt{solve\_ivp} with looser defaults.

\paragraph{Refinements for external solvers}
For new solvers we refined four rules: the guard rule compares estimated output sensitivity with the threshold, adaptive-step and monotone-update rules require stability and CFL limits, and the permutation rule separates split-scheme axis exchange.

\paragraph{Answer to RQ2}
Interventions confirmed 18 of 31 mismatch causes across both precisions; the remaining 13 rest on source analysis or comparison between precisions. Correcting implementation or input departures restored six of the seven double-precision exceptions to predicted roundoff agreement; the other was a split scheme that we had misread.

\subsection{RQ3: Effect of check selection on alarms and fault detection}
\label{sec:rq3}

\paragraph{Alarms}
Applying roundoff checks to all 59 MRs flagged 26 in \texttt{fp64}. The selected checks flagged 7 of 45, with 14 unassured MRs unchecked. Of the 19 alarms that disappeared, 10 came from MRs that moved to a refinement check and passed it, and 9 from MRs that were predicted unassured and not checked. These are not false-positive rates, since one remaining alarm is the ghost-cell defect. In \texttt{fp32}, alarms fell from 6/47 to 0/42, comprising 0/33 on roundoff checks and 0/9 on refinement checks, with 5 unassured MRs unchecked. Conversely, the rules withheld a roundoff check from 6 of the 33 relations that would pass it in \texttt{fp64}.

\paragraph{Accepting decay}
The policy of accepting either roundoff agreement or decay raised 13/59 alarms, but it missed both conservation defects: the PDEBench ghost-cell defect passed as a decaying violation, and on unmodified \texttt{pyro2} in Section~\ref{sec:rq4}, the policy raised no alarm on any of the 12 eligible relations. Uniform roundoff checks and scheme-based selection each flagged both defects.

\begin{table}[t]
\centering
\caption{Faults detected and alarms raised by each test strategy in double precision.}
\label{tab:faults}
\scriptsize
\setlength{\tabcolsep}{2.5pt}
\begin{tabular}{@{}llp{5.0cm}ccccc@{}}
\toprule
ID & Prog & Fault (key residual) & All roundoff & Relaxed $10^{-3}$ & Trusted filter & Accept decay$^\dagger$ & Selected \\
\midrule
\textsf{F01} & \texttt{CFD} & Real defect: missing $y/z$ ghost update (\texttt{energy} $2.18\text{e-}8$) & \checkmark & $\times$ & \checkmark & $\times$ & \checkmark \\
\textsf{F02} & \texttt{ADV} & Corrupted CFL guard $+10^{-3}$ (\texttt{time\_vel} $6.02\text{e-}6$) & ($\circ$) & ($\circ$) & $\times$ & $\times$ & $\times$ \\
\textsf{F03} & \texttt{ADV} & $5\text{e-}4$ right-interface flux asym.\ (\texttt{mass} $1.90\text{e-}2$) & \checkmark & \checkmark & \checkmark & \checkmark & \checkmark \\
\textsf{F04} & \texttt{ADV} & Spurious $10^{-5}\Delta t$ source drift (\texttt{homog} $6.25\text{e-}6$) & \checkmark & ($\circ$) & \checkmark & \checkmark & \checkmark \\
\textsf{F05} & \texttt{BUR} & Off-by-one $\Delta x = L/(N-1)$ (\texttt{galilean} ord.\ $0.98$) & ($\circ$) & ($\circ$) & $\times$ & $\times$ & $\times$ \\
\textsf{F06} & \texttt{BUR} & $5\text{e-}4$ viscous stencil asym.\ (\texttt{reflect} $4.36\text{e-}4$) & \checkmark & ($\circ$) & \checkmark & \checkmark & \checkmark \\
\textsf{F07} & \texttt{BUR} & $2\%$ convective flux coeff.\ error (\texttt{galilean} ord.\ $-0.02$) & ($\circ$) & ($\circ$) & $\times$ & \checkmark & \checkmark \\
\textsf{F08} & \texttt{RD}  & $5\text{e-}4$ diffusion stencil asym.\ (\texttt{reflect} $3.15\text{e-}3$) & \checkmark & \checkmark & \checkmark & \checkmark & \checkmark \\
\textsf{F09} & \texttt{CFD} & $5\text{e-}4$ right-interface mom.\ flux (\texttt{momentum} $1.49\text{e-}4$) & \checkmark & $\times$ & \checkmark & \checkmark & \checkmark \\
\textsf{F10} & \texttt{DR2} & Spurious $+5\text{e-}4\,u^2$ reaction term (\texttt{odd} $2.96\text{e-}4$) & ($\circ$) & $\times$ & $\times$ & ($\circ$) & ($\circ$) \\
\textsf{F11} & \texttt{DR2} & Spurious $+10^{-5}$ offset on diffusivity $D_u$ (\texttt{len\_diff} $1.85\text{e-}4$) & \checkmark & $\times$ & \checkmark & \checkmark & \checkmark \\
\textsf{F12} & \texttt{SWE} & PyClaw source term $5\text{e-}4\,\Delta t\,h$ (\texttt{reflect} $5.38\text{e-}6$) & \checkmark & $\times$ & \checkmark & \checkmark & \checkmark \\
\midrule
\multicolumn{3}{@{}l}{\textbf{Alarms / checked MRs}} & 26/59 & 4/59 & 0/33 & 13/59 & 7/45 \\
\multicolumn{3}{@{}l}{\textbf{Raw / clean detection} (of 12)} & 12/12 / 8/12 & 7/12 / 2/12 & 8/12 / 8/12 & 9/12 / 8/12 & 10/12 / \textbf{9/12} \\
\bottomrule
\end{tabular}
\par{\scriptsize\floatnote{} \checkmark{}: clean detection; ($\circ$): alarms also on the control; $\times$: no alarm. On these 59 MRs, type-based selection coincides with ``All roundoff''. Alarms are on the original programs; the trusted filter uses patched \texttt{CFD} for \textsf{F01} and \textsf{F09}. $^\dagger$Added post-hoc.}
\end{table}

\paragraph{Injected faults}
Of the 12 faults in Table~\ref{tab:faults}, selected checks cleanly detected 9, against 8 for uniform roundoff, the trusted filter and accepting decay. The one extra detection over uniform roundoff, a constructed convective-coefficient error visible only as a lost order, does not establish better detection. Relaxing the threshold to $10^{-3}$ or $10^{-2}$ left 2 or 1 clean detections and, like a trusted filter on the unmodified compressible solver, missed the real defect. Selected checks missed the corrupted CFL guard, whose MRs were skipped as unassured, and a uniform grid-spacing error that kept the order near one.

\paragraph{Answer to RQ3}
Scheme-based selection lowered alarms from 26/59 to 7/45, partly by skipping unassured relations, yet flagged both defects.

\paragraph{Sensitivity to specification sources}
One of the 60 model relations uses the code's viscosity law. Shallow-water reflection and axis exchange need bed symmetry, and mass conservation needs zero net boundary flux. The remaining 56 have a basis in the published models, assuming well-posed problems and compatible data. Three Darcy relations concern steady states, not finite-time outputs. On these 56, our four-class predictions matched 41/56 in \texttt{fp64} and 34/47 in \texttt{fp32}, leaving 28 mismatches, including the energy defect. With exact and roundoff merged, they matched 44/56 against 31/56 by type in \texttt{fp64} and 37/47 against 40/47 in \texttt{fp32}. Also excluding Darcy, sorption and shallow water gave 32/43 against 26/43 and 31/38 against 33/38. With the published viscosity probe set aside as before, selected checks raised 5/41 double-precision alarms and uniform roundoff checks 24/55. Without shallow-water reflection, neither policy cleanly detected F12, leaving 8/12 and 7/12 clean detections.

\paragraph{Two additional scaling tests}
On macOS (double precision, same grids and seeds), we tested two more relations outside the protocol. Doubling length, $D$ and time preserves $Du_x$ for either sorption boundary sign. Setting the initial RK45 steps of the two runs to 0.001 and 0.002 reduced the peak residual from $1.79\times10^{-3}$ to zero across nine pairs. Doubling depth and momenta while halving gravity doubles all flat-bed shallow-water fluxes. The peak depth residual was $2.97\times10^{-17}$, against $2.06\times10^{-2}$ with gravity unchanged.
\subsection{RQ4: External solvers and reproducibility}
\label{sec:rq4}
\label{sec:pyro2}

\paragraph{Predictions on \texttt{pyro2}.}
All 126 instances completed, and raising $\tauround$ from $10^{-11}$ to $10^{-10}$ changed no class. On the unmodified release, the predicted class matched in 11 of 14 MRs, as shown in Table~\ref{tab:pyro2}. In a comparison made after the results, type-based selection matched 4/14, or 9/14 with exact and roundoff merged, against 12/14 for our predictions. The unsplit advection solver preserved axis exchange to roundoff, unlike the split shallow-water solver. Across the 12 eligible relations, the selected checks raised two alarms, both from the defect below, against five for uniform roundoff checks, three of which were permitted decays.

\begin{table}[t]
\centering
\caption{MR residuals and convergence orders for \texttt{pyro2} in double precision.}
\label{tab:pyro2}
\scriptsize
\setlength{\tabcolsep}{3pt}
\begin{tabular}{@{}llllll@{}}
\toprule
Relation & Pred & Obs & Residual ($N=16/32/64$) & Order (repaired) \\
\midrule
\texttt{PYRO\_EUL/shift} (translation) & \clsB & \clsD & $2.05\text{e-}5$ / $5.94\text{e-}6$ / $1.70\text{e-}6$ & $1.80$ (\clsB: $0$) \\
\texttt{PYRO\_EUL/mass} (conservation) & \clsR & \clsD & $1.30\text{e-}6$ / $3.50\text{e-}7$ / $8.91\text{e-}8$ & $1.94$ (\clsR: $3.7\text{e-}16$) \\
\texttt{PYRO\_EUL/galilean} (permitted decay) & \clsD & \clsD & $1.79\text{e-}3$ / $4.33\text{e-}4$ / $9.13\text{e-}5$ & $2.25$ \\
\texttt{PYRO\_ADV/shift} (translation) & \clsB & \clsB & $0$ / $0$ / $0$ & $\infty$ \\
Other 10 relations & \multicolumn{4}{l}{9 match; advection mass was predicted \clsR{} and observed \clsB} \\
\midrule
All 14, unmodified / repaired & \multicolumn{4}{l}{11/14 / 13/14 (exact and roundoff merged: 12/14 / 14/14)} \\
\bottomrule
\end{tabular}
\par{\scriptsize\floatnote{} \texttt{pyro-hydro 4.5.1} (\texttt{PYRO\_EUL}: compressible Euler; \texttt{PYRO\_ADV}: linear advection); predictions were committed before execution. Parentheses show class and residual after repair; all 14 MRs are listed in the supplementary material.}
\end{table}

\paragraph{A second conservation defect}
The Euler translation and mass residuals decayed at nearly second order, passing an order check but failing the predicted roundoff checks. The artificial-viscosity loop stopped one index early in each direction. The coefficients on the right and top periodic faces therefore remained zero while those on the left and bottom faces did not, and Proposition~\ref{prop:cons} no longer applies. Extending those two loop bounds by one restored exact translation agreement and reduced mass drift to at most $3.70\times 10^{-16}$, as shown in Figure~\ref{fig:mechanisms}a. The divergence loop already covered the required vertices, so extending it as well had no effect in any of the 126 instances.

\begin{table}[htbp]
\centering
\caption{Prediction accuracy and agreement between observed classes on Linux and macOS.}
\label{tab:platforms}
\footnotesize
\begin{tabular*}{\linewidth}{@{\extracolsep{\fill}}lccc@{}}
\toprule
& \multicolumn{2}{c}{Prediction accuracy} & Observed class \\
\cmidrule(lr){2-3}
Test suite & Linux/x86\_64 & macOS/arm64 & agreement \\
\midrule
PDEBench, \texttt{fp64} & 59/76 (77.6\%) & 59/76 (77.6\%) & 74/76 (97.4\%) \\
PDEBench, \texttt{fp32} & 44/58 (75.9\%) & 43/58 (74.1\%) & 57/58 (98.3\%) \\
PDEBench, both precisions & 103/134 (76.9\%) & 102/134 (76.1\%) & 131/134 (97.8\%) \\
\midrule
\texttt{pyro2}, unmodified (\texttt{fp64}) & 11/14 (78.6\%) & 11/14 (78.6\%) & 14/14 (100\%) \\
\bottomrule
\end{tabular*}
\end{table}

\paragraph{Cross-platform reproducibility}
Table~\ref{tab:platforms} counts each MR--precision pair once. Only 696/1,206 PDEBench residuals were identical across platforms, yet just three observed classes changed: on macOS, advection reflection became exact in both precisions, costing two matches, and \texttt{DR2/odd} became exact in \texttt{fp64}, adding one. With exact and roundoff merged, 133/134 classes match.

\paragraph{Rule application}
Blinded to predictions and observations, the three models agreed on 123/134 pairs (Fleiss' $\kappa=0.925$); in 18 of these, the unanimous class differed from the observed one. Astra, Opus and Neon matched 61/76, 62/76 and 63/76 in \texttt{fp64} and 49/58, 46/58 and 47/58 in \texttt{fp32}. Because the models shared summaries written after the main study, this comparison tests rule application, not independent code reading. On \texttt{py-pde}, they matched 17, 18 and 18 of the 18 MRs, against 9 for type-based selection, whose errors all confused exact with roundoff, leaving the checks unchanged. The two heat-equation implementations agreed on all nine checks.

\paragraph{Answer to RQ4}
The selected checks exposed a second defect. Accuracy was similar across platforms, and models given shared summaries largely agreed when applying the rules.

\section{Discussion}
\label{sec:discussion}
Predicting decay for compressible-flow energy would have improved accuracy but hidden a defect, so testers should investigate every failed roundoff check. Table~\ref{tab:implications} summarizes the guidance.

\begin{table}[!htbp]
\centering
\caption{Factors affecting the choice of test criteria for MRs.}
\label{tab:implications}
\scriptsize
\begin{tabular}{@{}p{3.6cm}p{4.0cm}p{5.2cm}@{}}
\toprule
Finding & Evidence & What a tester can do \\
\midrule
Defect residuals can decay & CFD energy; \texttt{pyro2} mass and translation & Check for discrete conservation or equivariance \\
Splitting can break symmetry & Shallow-water axis exchange & Test for decay under refinement \\
Preservation varies within types & Equivariance spans all four classes & Select checks per relation and program \\
Loose thresholds mask errors & Single-precision results & Estimate discretization error before thresholding \\
Guards can mask faults & 8/14 matches; F02 missed & Review constants and tolerances separately \\
\bottomrule
\end{tabular}
\end{table}

\section{Threats to validity}
\label{sec:threats}
The comparisons were designed post hoc and 11 of the 12 faults were constructed; both may favor our rules. Reading the code before selecting MRs risks missing discrepancies with the specifications. Errors in the shared summaries may affect all three models. The constant initial data for sorption violate the left-boundary compatibility assumed for comparison. Merging exact and roundoff evaluates check selection, not the predicted class; the single-precision threshold hides four decaying relations. Smooth inputs may inflate agreement. MRs within a solver share code, and with only five single-precision solvers two-sided permutation tests are limited to $p\ge0.0625$. The cross-platform rerun changed hardware and libraries together, so we cannot separate their effects.

\section{Related work}
\label{sec:related}

Domain properties have guided tests of nuclear simulations~\cite{li2021nuit,zhao2026htgr}, numerical models~\cite{he2020testing} and physics engines~\cite{xiao2023phyfu}. MRs can be predicted~\cite{kanewala2016predicting}, transferred~\cite{zhao2026simimr}, generated by language models~\cite{zhang2025llmmr}, organized by model levels~\cite{yang2020mrhm,li2022mrhm} or derived from operator algebra~\cite{li2026noether}.

Code verification and refinement tests assess discretization error~\cite{roy2005verification,salari2000mms,chen2002pde,yan2025pde}. Numerical analysis explains rounding~\cite{higham2002accuracy}, structure preservation~\cite{arnold2010feec,mclachlan2016bseries,bihlo2017symmetry}, dissipation~\cite{robertson2010galilean} and stability~\cite{ranocha2022stepsize}, and several solver studies test invariance~\cite{stone2008athena,stone2020athenapp,fleischmann2019symmetry,ward2021mom6,garvigualda2026pinn}. Oracle criteria~\cite{barr2015oracle,kanewala2014slr} include error budgets~\cite{roy2011vv} and reference-based bounds~\cite{shi2026numoracle}; we instead select a check for each MR without reference code.

\section{Conclusions}
\label{sec:conclusion}
A decaying violation is acceptable only if the discrete scheme permits it. Roundoff checks chosen by analyzing the scheme and code exposed two conservation defects that refinement checks would have missed. In single precision, however, our selection showed no advantage over MR type. Historical faults and implicit, finite-element and 3D solvers warrant further study.

\section*{Data Availability}
The anonymous archive at \url{https://doi.org/10.5281/zenodo.25867992} contains the protocols, code, results and SHA-256 checksums (PDEBench \texttt{4ff3e3a}, \texttt{pyro-hydro 4.5.1}). It also includes the retrospective specification audit, subset analyses and two additional scaling tests.

\bibliographystyle{ACM-Reference-Format}
\bibliography{references}


\begin{thebibliography}{36}

%%% the Web address.

\ifx \showCODEN    \undefined \def \showCODEN     #1{\unskip}     \fi
\ifx \showISBNx    \undefined \def \showISBNx     #1{\unskip}     \fi
\ifx \showISBNxiii \undefined \def \showISBNxiii  #1{\unskip}     \fi
\ifx \showISSN     \undefined \def \showISSN      #1{\unskip}     \fi
\ifx \showLCCN     \undefined \def \showLCCN      #1{\unskip}     \fi
\ifx \shownote     \undefined \def \shownote      #1{#1}          \fi
\ifx \showarticletitle \undefined \def \showarticletitle #1{#1}   \fi
\ifx \showURL      \undefined \def \showURL       {\relax}        \fi
% invisible to TeX
\providecommand\bibfield[2]{#2}
\providecommand\bibinfo[2]{#2}
\providecommand\natexlab[1]{#1}
\providecommand\showeprint[2][]{arXiv:#2}

\bibitem[Takamoto et~al\mbox{.}(2022)]%
        {takamoto2022pdebench}
\bibfield{author}{\bibinfo{person}{Makoto Takamoto}, \bibinfo{person}{Timothy
  Praditia}, \bibinfo{person}{Raphael Leiteritz}, \bibinfo{person}{Daniel
  MacKinlay}, \bibinfo{person}{Francesco Alesiani}, \bibinfo{person}{Dirk
  Pfl{\"u}ger}, {and} \bibinfo{person}{Mathias Niepert}.}
  \bibinfo{year}{2022}\natexlab{}.
\newblock \showarticletitle{{PDEBench}: An Extensive Benchmark for Scientific
  Machine Learning}. In \bibinfo{booktitle}{\emph{Advances in Neural
  Information Processing Systems ({NeurIPS} 2022 Datasets and Benchmarks
  Track)}}, Vol.~\bibinfo{volume}{35}. \bibinfo{pages}{1596--1611}.
\newblock
\href{https://doi.org/10.48550/arXiv.2210.07182}{doi:\nolinkurl{10.48550/arXiv.2210.07182}}


\bibitem[Li et~al\mbox{.}(2026)]%
        {li2026surrogate}
\bibfield{author}{\bibinfo{person}{Meng Li}, \bibinfo{person}{Xiaohua Yang},
  \bibinfo{person}{Jie Liu}, {and} \bibinfo{person}{Shiyu Yan}.}
  \bibinfo{year}{2026}\natexlab{}.
\newblock \showarticletitle{Progress and Challenges in Verification and
  Validation of Surrogate Models for Nuclear Engineering}.
\newblock \bibinfo{journal}{\emph{Progress in Nuclear Energy}}
  \bibinfo{volume}{200} (\bibinfo{year}{2026}), \bibinfo{pages}{106527}.
\newblock
\href{https://doi.org/10.1016/j.pnucene.2026.106527}{doi:\nolinkurl{10.1016/j.pnucene.2026.106527}}


\bibitem[Barr et~al\mbox{.}(2015)]%
        {barr2015oracle}
\bibfield{author}{\bibinfo{person}{Earl~T. Barr}, \bibinfo{person}{Mark
  Harman}, \bibinfo{person}{Phil McMinn}, \bibinfo{person}{Muzammil Shahbaz},
  {and} \bibinfo{person}{Shin Yoo}.} \bibinfo{year}{2015}\natexlab{}.
\newblock \showarticletitle{The Oracle Problem in Software Testing: A Survey}.
\newblock \bibinfo{journal}{\emph{IEEE Transactions on Software Engineering}}
  \bibinfo{volume}{41}, \bibinfo{number}{5} (\bibinfo{year}{2015}),
  \bibinfo{pages}{507--525}.
\newblock
\href{https://doi.org/10.1109/TSE.2014.2372785}{doi:\nolinkurl{10.1109/TSE.2014.2372785}}


\bibitem[Kanewala and Bieman(2014)]%
        {kanewala2014slr}
\bibfield{author}{\bibinfo{person}{Upulee Kanewala} {and}
  \bibinfo{person}{James~M. Bieman}.} \bibinfo{year}{2014}\natexlab{}.
\newblock \showarticletitle{Testing Scientific Software: A Systematic
  Literature Review}.
\newblock \bibinfo{journal}{\emph{Information and Software Technology}}
  \bibinfo{volume}{56}, \bibinfo{number}{10} (\bibinfo{year}{2014}),
  \bibinfo{pages}{1219--1232}.
\newblock
\href{https://doi.org/10.1016/j.infsof.2014.05.006}{doi:\nolinkurl{10.1016/j.infsof.2014.05.006}}


\bibitem[Salari and Knupp(2000)]%
        {salari2000mms}
\bibfield{author}{\bibinfo{person}{Kambiz Salari} {and}
  \bibinfo{person}{Patrick Knupp}.} \bibinfo{year}{2000}\natexlab{}.
\newblock \bibinfo{booktitle}{\emph{Code Verification by the Method of
  Manufactured Solutions}}.
\newblock \bibinfo{type}{{T}echnical {R}eport} SAND2000-1444.
  \bibinfo{institution}{Sandia National Laboratories}.
\newblock
\href{https://doi.org/10.2172/759450}{doi:\nolinkurl{10.2172/759450}}


\bibitem[Chen et~al\mbox{.}(1998)]%
        {chen1998mt}
\bibfield{author}{\bibinfo{person}{Tsong~Yueh Chen}, \bibinfo{person}{Shing-Chi
  Cheung}, {and} \bibinfo{person}{Siu-Ming Yiu}.}
  \bibinfo{year}{1998}\natexlab{}.
\newblock \bibinfo{booktitle}{\emph{Metamorphic Testing: A New Approach for
  Generating Next Test Cases}}.
\newblock \bibinfo{type}{{T}echnical {R}eport} HKUST-CS98-01.
  \bibinfo{institution}{Department of Computer Science, The Hong Kong
  University of Science and Technology}.
\newblock
\href{https://doi.org/10.48550/arXiv.2002.12543}{doi:\nolinkurl{10.48550/arXiv.2002.12543}}


\bibitem[Segura et~al\mbox{.}(2016)]%
        {segura2016survey}
\bibfield{author}{\bibinfo{person}{Sergio Segura}, \bibinfo{person}{Gordon
  Fraser}, \bibinfo{person}{Ana~B. S{\'a}nchez}, {and} \bibinfo{person}{Antonio
  Ruiz-Cort{\'e}s}.} \bibinfo{year}{2016}\natexlab{}.
\newblock \showarticletitle{A Survey on Metamorphic Testing}.
\newblock \bibinfo{journal}{\emph{IEEE Transactions on Software Engineering}}
  \bibinfo{volume}{42}, \bibinfo{number}{9} (\bibinfo{year}{2016}),
  \bibinfo{pages}{805--824}.
\newblock
\href{https://doi.org/10.1109/TSE.2016.2532875}{doi:\nolinkurl{10.1109/TSE.2016.2532875}}


\bibitem[Chen et~al\mbox{.}(2018)]%
        {chen2018review}
\bibfield{author}{\bibinfo{person}{Tsong~Yueh Chen}, \bibinfo{person}{Fei-Ching
  Kuo}, \bibinfo{person}{Huai Liu}, \bibinfo{person}{Pak-Lok Poon},
  \bibinfo{person}{Dave Towey}, \bibinfo{person}{T.~H. Tse}, {and}
  \bibinfo{person}{Zhi~Quan Zhou}.} \bibinfo{year}{2018}\natexlab{}.
\newblock \showarticletitle{Metamorphic Testing: A Review of Challenges and
  Opportunities}.
\newblock \bibinfo{journal}{\emph{Comput. Surveys}} \bibinfo{volume}{51},
  \bibinfo{number}{1}, Article \bibinfo{articleno}{4} (\bibinfo{year}{2018}),
  \bibinfo{numpages}{27}~pages.
\newblock
\href{https://doi.org/10.1145/3143561}{doi:\nolinkurl{10.1145/3143561}}


\bibitem[Chen et~al\mbox{.}(2002)]%
        {chen2002pde}
\bibfield{author}{\bibinfo{person}{Tsong~Yueh Chen}, \bibinfo{person}{Jianqiang
  Feng}, {and} \bibinfo{person}{T.~H. Tse}.} \bibinfo{year}{2002}\natexlab{}.
\newblock \showarticletitle{Metamorphic Testing of Programs on Partial
  Differential Equations: A Case Study}. In
  \bibinfo{booktitle}{\emph{Proceedings of the 26th Annual International
  Computer Software and Applications Conference ({COMPSAC})}}.
  \bibinfo{pages}{327--333}.
\newblock
\href{https://doi.org/10.1109/CMPSAC.2002.1045022}{doi:\nolinkurl{10.1109/CMPSAC.2002.1045022}}


\bibitem[Li et~al\mbox{.}(2022)]%
        {li2022mrhm}
\bibfield{author}{\bibinfo{person}{Meng Li}, \bibinfo{person}{Xiaohua Yang},
  \bibinfo{person}{Shiyu Yan}, \bibinfo{person}{Jie Liu},
  \bibinfo{person}{Yusheng Liu}, {and} \bibinfo{person}{Jun Sun}.}
  \bibinfo{year}{2022}\natexlab{}.
\newblock \showarticletitle{A Lightweight Verification Method Based on
  Metamorphic Relation for Nuclear Power Software}.
\newblock \bibinfo{journal}{\emph{Frontiers in Energy Research}}
  \bibinfo{volume}{10} (\bibinfo{year}{2022}), \bibinfo{pages}{788753}.
\newblock
\href{https://doi.org/10.3389/fenrg.2022.788753}{doi:\nolinkurl{10.3389/fenrg.2022.788753}}


\bibitem[Zhao et~al\mbox{.}(2026)]%
        {zhao2026htgr}
\bibfield{author}{\bibinfo{person}{Yin Zhao}, \bibinfo{person}{Meng Li},
  \bibinfo{person}{Ke Zhang}, \bibinfo{person}{Xiaohua Yang},
  \bibinfo{person}{Jie Liu}, {and} \bibinfo{person}{Shiyu Yan}.}
  \bibinfo{year}{2026}\natexlab{}.
\newblock \showarticletitle{Verification of Multi-Scale Coupling Program for
  High Temperature Gas-Cooled Reactor Based on Metamorphic Testing}.
\newblock \bibinfo{journal}{\emph{Annals of Nuclear Energy}}
  \bibinfo{volume}{226} (\bibinfo{year}{2026}), \bibinfo{pages}{111846}.
\newblock
\href{https://doi.org/10.1016/j.anucene.2025.111846}{doi:\nolinkurl{10.1016/j.anucene.2025.111846}}


\bibitem[LeVeque(2002)]%
        {leveque2002fvm}
\bibfield{author}{\bibinfo{person}{Randall~J. LeVeque}.}
  \bibinfo{year}{2002}\natexlab{}.
\newblock \bibinfo{booktitle}{\emph{Finite Volume Methods for Hyperbolic
  Problems}}.
\newblock \bibinfo{publisher}{Cambridge University Press}.
\newblock
\href{https://doi.org/10.1017/CBO9780511791253}{doi:\nolinkurl{10.1017/CBO9780511791253}}


\bibitem[Li et~al\mbox{.}(2026)]%
        {li2026noether}
\bibfield{author}{\bibinfo{person}{Meng Li}, \bibinfo{person}{Xiaohua Yang},
  \bibinfo{person}{Jie Liu}, {and} \bibinfo{person}{Shiyu Yan}.}
  \bibinfo{year}{2026}\natexlab{}.
\newblock \bibinfo{title}{{NOETHER}: A Constructive Framework for Metamorphic
  Pattern Discovery from Operator Algebras}.
\newblock \bibinfo{howpublished}{arXiv preprint arXiv:2605.17390}.
\newblock
\href{https://doi.org/10.48550/arXiv.2605.17390}{doi:\nolinkurl{10.48550/arXiv.2605.17390}}


\bibitem[Roy(2005)]%
        {roy2005verification}
\bibfield{author}{\bibinfo{person}{Christopher~J. Roy}.}
  \bibinfo{year}{2005}\natexlab{}.
\newblock \showarticletitle{Review of Code and Solution Verification Procedures
  for Computational Simulation}.
\newblock \bibinfo{journal}{\emph{J. Comput. Phys.}} \bibinfo{volume}{205},
  \bibinfo{number}{1} (\bibinfo{year}{2005}), \bibinfo{pages}{131--156}.
\newblock
\href{https://doi.org/10.1016/j.jcp.2004.10.036}{doi:\nolinkurl{10.1016/j.jcp.2004.10.036}}


\bibitem[Shi(2026)]%
        {shi2026numoracle}
\bibfield{author}{\bibinfo{person}{Xinyi Shi}.}
  \bibinfo{year}{2026}\natexlab{}.
\newblock \bibinfo{title}{Beyond \texttt{atol} and \texttt{rtol}: Sound Test
  Oracles for Low-Precision {GPU} Kernels}.
\newblock \bibinfo{howpublished}{arXiv preprint arXiv:2610.38983}.
\newblock
\href{https://doi.org/10.48550/arXiv.2610.38983}{doi:\nolinkurl{10.48550/arXiv.2610.38983}}


\bibitem[Higham(2002)]%
        {higham2002accuracy}
\bibfield{author}{\bibinfo{person}{Nicholas~J. Higham}.}
  \bibinfo{year}{2002}\natexlab{}.
\newblock \bibinfo{booktitle}{\emph{Accuracy and Stability of Numerical
  Algorithms} (\bibinfo{edition}{2nd} ed.)}.
\newblock \bibinfo{publisher}{Society for Industrial and Applied Mathematics}.
\newblock
\href{https://doi.org/10.1137/1.9780898718027}{doi:\nolinkurl{10.1137/1.9780898718027}}


\bibitem[Yang et~al\mbox{.}(2020)]%
        {yang2020mrhm}
\bibfield{author}{\bibinfo{person}{Xiaohua Yang}, \bibinfo{person}{Shiyu Yan},
  \bibinfo{person}{Jie Liu}, {and} \bibinfo{person}{Meng Li}.}
  \bibinfo{year}{2020}\natexlab{}.
\newblock \showarticletitle{Hierarchical Classification Model for Metamorphic
  Relations of Scientific Computing Programs}.
\newblock \bibinfo{journal}{\emph{Computer Science}} \bibinfo{volume}{47},
  \bibinfo{number}{11A} (\bibinfo{year}{2020}), \bibinfo{pages}{557--561}.
\newblock
\href{https://doi.org/10.11896/jsjkx.200200015}{doi:\nolinkurl{10.11896/jsjkx.200200015}}
\urldef\tempurl%
\url{https://www.jsjkx.com/EN/Y2020/V47/I11A/557}
\showURL{%
\tempurl}
\newblock
\shownote{In Chinese}.


\bibitem[Roy and Oberkampf(2011)]%
        {roy2011vv}
\bibfield{author}{\bibinfo{person}{Christopher~J. Roy} {and}
  \bibinfo{person}{William~L. Oberkampf}.} \bibinfo{year}{2011}\natexlab{}.
\newblock \showarticletitle{A Comprehensive Framework for Verification,
  Validation, and Uncertainty Quantification in Scientific Computing}.
\newblock \bibinfo{journal}{\emph{Computer Methods in Applied Mechanics and
  Engineering}} \bibinfo{volume}{200}, \bibinfo{number}{25--28}
  (\bibinfo{year}{2011}), \bibinfo{pages}{2131--2144}.
\newblock
\href{https://doi.org/10.1016/j.cma.2011.03.016}{doi:\nolinkurl{10.1016/j.cma.2011.03.016}}


\bibitem[Stone et~al\mbox{.}(2020)]%
        {stone2020athenapp}
\bibfield{author}{\bibinfo{person}{James~M. Stone}, \bibinfo{person}{Kengo
  Tomida}, \bibinfo{person}{Christopher~J. White}, {and}
  \bibinfo{person}{Kyle~G. Felker}.} \bibinfo{year}{2020}\natexlab{}.
\newblock \showarticletitle{The {Athena++} Adaptive Mesh Refinement Framework:
  Design and Magnetohydrodynamic Solvers}.
\newblock \bibinfo{journal}{\emph{The Astrophysical Journal Supplement Series}}
  \bibinfo{volume}{249}, \bibinfo{number}{1} (\bibinfo{year}{2020}),
  \bibinfo{pages}{4}.
\newblock
\href{https://doi.org/10.3847/1538-4365/ab929b}{doi:\nolinkurl{10.3847/1538-4365/ab929b}}


\bibitem[Robertson et~al\mbox{.}(2010)]%
        {robertson2010galilean}
\bibfield{author}{\bibinfo{person}{Brant~E. Robertson},
  \bibinfo{person}{Andrey~V. Kravtsov}, \bibinfo{person}{Nickolay~Y. Gnedin},
  \bibinfo{person}{Tom Abel}, {and} \bibinfo{person}{Douglas~H. Rudd}.}
  \bibinfo{year}{2010}\natexlab{}.
\newblock \showarticletitle{Computational {Eulerian} Hydrodynamics and
  {Galilean} Invariance}.
\newblock \bibinfo{journal}{\emph{Monthly Notices of the Royal Astronomical
  Society}} \bibinfo{volume}{401}, \bibinfo{number}{4} (\bibinfo{year}{2010}),
  \bibinfo{pages}{2463--2476}.
\newblock
\href{https://doi.org/10.1111/j.1365-2966.2009.15823.x}{doi:\nolinkurl{10.1111/j.1365-2966.2009.15823.x}}


\bibitem[Harpole et~al\mbox{.}(2019)]%
        {harpole2019pyro}
\bibfield{author}{\bibinfo{person}{Alice Harpole}, \bibinfo{person}{Michael
  Zingale}, \bibinfo{person}{Ian Hawke}, {and} \bibinfo{person}{Taher
  Chegini}.} \bibinfo{year}{2019}\natexlab{}.
\newblock \showarticletitle{pyro: a framework for hydrodynamics explorations
  and prototyping}.
\newblock \bibinfo{journal}{\emph{Journal of Open Source Software}}
  \bibinfo{volume}{4}, \bibinfo{number}{34} (\bibinfo{year}{2019}),
  \bibinfo{pages}{1265}.
\newblock
\href{https://doi.org/10.21105/joss.01265}{doi:\nolinkurl{10.21105/joss.01265}}


\bibitem[Stone et~al\mbox{.}(2008)]%
        {stone2008athena}
\bibfield{author}{\bibinfo{person}{James~M. Stone}, \bibinfo{person}{Thomas~A.
  Gardiner}, \bibinfo{person}{Peter Teuben}, \bibinfo{person}{John~F. Hawley},
  {and} \bibinfo{person}{Jacob~B. Simon}.} \bibinfo{year}{2008}\natexlab{}.
\newblock \showarticletitle{{Athena}: A New Code for Astrophysical {MHD}}.
\newblock \bibinfo{journal}{\emph{The Astrophysical Journal Supplement Series}}
  \bibinfo{volume}{178}, \bibinfo{number}{1} (\bibinfo{year}{2008}),
  \bibinfo{pages}{137--177}.
\newblock
\href{https://doi.org/10.1086/588755}{doi:\nolinkurl{10.1086/588755}}


\bibitem[Ranocha et~al\mbox{.}(2022)]%
        {ranocha2022stepsize}
\bibfield{author}{\bibinfo{person}{Hendrik Ranocha}, \bibinfo{person}{Lisandro
  Dalcin}, \bibinfo{person}{Matteo Parsani}, {and} \bibinfo{person}{David~I.
  Ketcheson}.} \bibinfo{year}{2022}\natexlab{}.
\newblock \showarticletitle{Optimized {Runge--Kutta} Methods with Automatic
  Step Size Control for Compressible Computational Fluid Dynamics}.
\newblock \bibinfo{journal}{\emph{Communications on Applied Mathematics and
  Computation}} \bibinfo{volume}{4}, \bibinfo{number}{4}
  (\bibinfo{year}{2022}), \bibinfo{pages}{1191--1228}.
\newblock
\href{https://doi.org/10.1007/s42967-021-00159-w}{doi:\nolinkurl{10.1007/s42967-021-00159-w}}


\bibitem[Li et~al\mbox{.}(2021)]%
        {li2021nuit}
\bibfield{author}{\bibinfo{person}{Meng Li}, \bibinfo{person}{Lijun Wang},
  \bibinfo{person}{Wei Yue}, \bibinfo{person}{Bei Liu}, \bibinfo{person}{Jiawei
  Liu}, \bibinfo{person}{Zixi Liu}, \bibinfo{person}{Shiyu Yan}, {and}
  \bibinfo{person}{Xiaohua Yang}.} \bibinfo{year}{2021}\natexlab{}.
\newblock \showarticletitle{Metamorphic Testing of the {NUIT} Code Based on
  Burnup Time}.
\newblock \bibinfo{journal}{\emph{Annals of Nuclear Energy}}
  \bibinfo{volume}{153} (\bibinfo{year}{2021}), \bibinfo{pages}{108027}.
\newblock
\href{https://doi.org/10.1016/j.anucene.2020.108027}{doi:\nolinkurl{10.1016/j.anucene.2020.108027}}


\bibitem[He et~al\mbox{.}(2020)]%
        {he2020testing}
\bibfield{author}{\bibinfo{person}{Xiao He}, \bibinfo{person}{Xingwei Wang},
  \bibinfo{person}{Jia Shi}, {and} \bibinfo{person}{Yi Liu}.}
  \bibinfo{year}{2020}\natexlab{}.
\newblock \showarticletitle{Testing High Performance Numerical Simulation
  Programs: Experience, Lessons Learned, and Open Issues}. In
  \bibinfo{booktitle}{\emph{Proceedings of the 29th {ACM} {SIGSOFT}
  International Symposium on Software Testing and Analysis ({ISSTA})}}.
  \bibinfo{pages}{502--515}.
\newblock
\href{https://doi.org/10.1145/3395363.3397382}{doi:\nolinkurl{10.1145/3395363.3397382}}


\bibitem[Xiao et~al\mbox{.}(2023)]%
        {xiao2023phyfu}
\bibfield{author}{\bibinfo{person}{Dongwei Xiao}, \bibinfo{person}{Zhibo Liu},
  {and} \bibinfo{person}{Shuai Wang}.} \bibinfo{year}{2023}\natexlab{}.
\newblock \showarticletitle{{PhyFu}: Fuzzing Modern Physics Simulation
  Engines}. In \bibinfo{booktitle}{\emph{Proceedings of the 38th {IEEE}/{ACM}
  International Conference on Automated Software Engineering ({ASE})}}.
  \bibinfo{pages}{1579--1591}.
\newblock
\href{https://doi.org/10.1109/ASE56229.2023.00054}{doi:\nolinkurl{10.1109/ASE56229.2023.00054}}


\bibitem[Kanewala et~al\mbox{.}(2016)]%
        {kanewala2016predicting}
\bibfield{author}{\bibinfo{person}{Upulee Kanewala}, \bibinfo{person}{James~M.
  Bieman}, {and} \bibinfo{person}{Asa Ben-Hur}.}
  \bibinfo{year}{2016}\natexlab{}.
\newblock \showarticletitle{Predicting Metamorphic Relations for Testing
  Scientific Software: A Machine Learning Approach Using Graph Kernels}.
\newblock \bibinfo{journal}{\emph{Software Testing, Verification and
  Reliability}} \bibinfo{volume}{26}, \bibinfo{number}{3}
  (\bibinfo{year}{2016}), \bibinfo{pages}{245--269}.
\newblock
\href{https://doi.org/10.1002/stvr.1594}{doi:\nolinkurl{10.1002/stvr.1594}}


\bibitem[Zhao et~al\mbox{.}(2026)]%
        {zhao2026simimr}
\bibfield{author}{\bibinfo{person}{Yin Zhao}, \bibinfo{person}{Meng Li},
  \bibinfo{person}{Zhuting Luo}, \bibinfo{person}{Xiaohua Yang},
  \bibinfo{person}{Jie Liu}, \bibinfo{person}{Shiyu Yan}, {and}
  \bibinfo{person}{Tao Yu}.} \bibinfo{year}{2026}\natexlab{}.
\newblock \showarticletitle{A Metamorphic Relation Recommendation Method
  Utilizing Program Syntax and Semantic Similarity}.
\newblock \bibinfo{journal}{\emph{Journal of King Saud University Computer and
  Information Sciences}} \bibinfo{volume}{38}, \bibinfo{number}{4}
  (\bibinfo{year}{2026}), \bibinfo{pages}{167}.
\newblock
\href{https://doi.org/10.1007/s44443-026-00597-7}{doi:\nolinkurl{10.1007/s44443-026-00597-7}}


\bibitem[Zhang et~al\mbox{.}(2025)]%
        {zhang2025llmmr}
\bibfield{author}{\bibinfo{person}{Jiaming Zhang}, \bibinfo{person}{Chang-ai
  Sun}, \bibinfo{person}{Huai Liu}, {and} \bibinfo{person}{Sijin Dong}.}
  \bibinfo{year}{2025}\natexlab{}.
\newblock \showarticletitle{Can Large Language Models Discover Metamorphic
  Relations? A Large-Scale Empirical Study}. In
  \bibinfo{booktitle}{\emph{Proceedings of the 2025 {IEEE} International
  Conference on Software Analysis, Evolution and Reengineering ({SANER})}}.
  \bibinfo{pages}{24--35}.
\newblock
\href{https://doi.org/10.1109/SANER64311.2025.00011}{doi:\nolinkurl{10.1109/SANER64311.2025.00011}}


\bibitem[Yan and Zhu(2025)]%
        {yan2025pde}
\bibfield{author}{\bibinfo{person}{Shiyu Yan} {and} \bibinfo{person}{Hong
  Zhu}.} \bibinfo{year}{2025}\natexlab{}.
\newblock \showarticletitle{Metamorphic Testing on Scientific Programs for
  Solving Second-Order Elliptic Differential Equations}.
\newblock \bibinfo{journal}{\emph{Software Testing, Verification and
  Reliability}} \bibinfo{volume}{35}, \bibinfo{number}{1}
  (\bibinfo{year}{2025}), \bibinfo{pages}{e1912}.
\newblock
\href{https://doi.org/10.1002/stvr.1912}{doi:\nolinkurl{10.1002/stvr.1912}}


\bibitem[Arnold et~al\mbox{.}(2010)]%
        {arnold2010feec}
\bibfield{author}{\bibinfo{person}{Douglas~N. Arnold},
  \bibinfo{person}{Richard~S. Falk}, {and} \bibinfo{person}{Ragnar Winther}.}
  \bibinfo{year}{2010}\natexlab{}.
\newblock \showarticletitle{Finite Element Exterior Calculus: From {Hodge}
  Theory to Numerical Stability}.
\newblock \bibinfo{journal}{\emph{Bull. Amer. Math. Soc.}}
  \bibinfo{volume}{47}, \bibinfo{number}{2} (\bibinfo{year}{2010}),
  \bibinfo{pages}{281--354}.
\newblock
\href{https://doi.org/10.1090/S0273-0979-10-01278-4}{doi:\nolinkurl{10.1090/S0273-0979-10-01278-4}}


\bibitem[McLachlan et~al\mbox{.}(2016)]%
        {mclachlan2016bseries}
\bibfield{author}{\bibinfo{person}{Robert~I. McLachlan}, \bibinfo{person}{Klas
  Modin}, \bibinfo{person}{Hans Munthe-Kaas}, {and} \bibinfo{person}{Olivier
  Verdier}.} \bibinfo{year}{2016}\natexlab{}.
\newblock \showarticletitle{{B}-Series Methods Are Exactly the Affine
  Equivariant Methods}.
\newblock \bibinfo{journal}{\emph{Numer. Math.}} \bibinfo{volume}{133},
  \bibinfo{number}{3} (\bibinfo{year}{2016}), \bibinfo{pages}{599--622}.
\newblock
\href{https://doi.org/10.1007/s00211-015-0753-2}{doi:\nolinkurl{10.1007/s00211-015-0753-2}}


\bibitem[Bihlo and Valiquette(2017)]%
        {bihlo2017symmetry}
\bibfield{author}{\bibinfo{person}{Alexander Bihlo} {and}
  \bibinfo{person}{Francis Valiquette}.} \bibinfo{year}{2017}\natexlab{}.
\newblock \showarticletitle{Symmetry-Preserving Numerical Schemes}.
\newblock In \bibinfo{booktitle}{\emph{Symmetries and Integrability of
  Difference Equations}}. \bibinfo{publisher}{Springer International
  Publishing}, \bibinfo{pages}{261--324}.
\newblock
\href{https://doi.org/10.1007/978-3-319-56666-5_6}{doi:\nolinkurl{10.1007/978-3-319-56666-5_6}}


\bibitem[Fleischmann et~al\mbox{.}(2019)]%
        {fleischmann2019symmetry}
\bibfield{author}{\bibinfo{person}{Nico Fleischmann}, \bibinfo{person}{Stefan
  Adami}, {and} \bibinfo{person}{Nikolaus~A. Adams}.}
  \bibinfo{year}{2019}\natexlab{}.
\newblock \showarticletitle{Numerical Symmetry-Preserving Techniques for
  Low-Dissipation Shock-Capturing Schemes}.
\newblock \bibinfo{journal}{\emph{Computers \& Fluids}}  \bibinfo{volume}{189}
  (\bibinfo{year}{2019}), \bibinfo{pages}{94--107}.
\newblock
\href{https://doi.org/10.1016/j.compfluid.2019.04.004}{doi:\nolinkurl{10.1016/j.compfluid.2019.04.004}}


\bibitem[Ward(2021)]%
        {ward2021mom6}
\bibfield{author}{\bibinfo{person}{Marshall Ward}.}
  \bibinfo{year}{2021}\natexlab{}.
\newblock \bibinfo{title}{Dimensional and Rotational Testing of {MOM6}}.
\newblock \bibinfo{howpublished}{{FortranCon} 2021 Presentation}.
\newblock
\urldef\tempurl%
\url{https://marshallward.org/fortrancon2021}
\showURL{%
\tempurl}


\bibitem[Garv{\'i}-Gualda(2026)]%
        {garvigualda2026pinn}
\bibfield{author}{\bibinfo{person}{Jes{\'u}s Garv{\'i}-Gualda}.}
  \bibinfo{year}{2026}\natexlab{}.
\newblock \showarticletitle{Reproducibility and Representation Invariance in
  Physics-Informed {Navier--Stokes} Solvers: A Finite-Precision Equivalence Gap
  and Its Exact Control}.
\newblock \bibinfo{journal}{\emph{Physics of Fluids}} \bibinfo{volume}{38},
  \bibinfo{number}{11} (\bibinfo{year}{2026}), \bibinfo{pages}{113604}.
\newblock
\href{https://doi.org/10.1063/5.0353131}{doi:\nolinkurl{10.1063/5.0353131}}


\end{thebibliography}
\clearpage
\appendix
\section{Original prediction rules and MR catalog}
\label{app:catalog}

Table~\ref{tab:rq1} gives counts, Table~\ref{tab:catalog} individual predictions and Table~\ref{tab:confusion} confusion matrices. Linearity and adjoint reciprocity require linear equations. Diffusion rules out time reversal and finite dependence; shocks preclude time reversal in SWE. Boundary conditions restrict shifts, reflection and scaling. DAR and SOR do not record boundary fluxes. Table~\ref{tab:verbatim_rules} gives the original rules; RQ2 refinements apply only to external solvers. Table~\ref{tab:mispred} lists mismatches.

\begin{table}[!htbp]
\centering
\caption{Candidate MR counts and prediction accuracy by solver.}
\label{tab:rq1}
\scriptsize

\setlength{\tabcolsep}{3pt}
\begin{tabular}{@{}lccccccccccccc@{}}
\toprule
Prog & \textsf{EQV} & \textsf{LIN} & \textsf{SEM} & \textsf{REV} & \textsf{ORD} & \textsf{ADJ} & \textsf{INV} & \textsf{DEP} & \textsf{LIM} & \clsNA & Total & \texttt{fp64} Acc. & \texttt{fp32} Acc. \\
\midrule
\texttt{ADV} & 6 & 2 & 1 & 1 & 1 & 1 & 1 & 1 & 1 & 0 & 15 & 14/15 (93.3\%) & 11/15 (73.3\%) \\
\texttt{BUR} & 5 & 0 & 1 & 0 & 1 & 0 & 1 & 0 & 1 & 2 & 11 & 7/11 (63.6\%)  & 9/11 (81.8\%) \\
\texttt{RD}  & 4 & 0 & 1 & 0 & 1 & 0 & 0 & 0 & 1 & 2 & 9  & 6/9 (66.7\%)   & 7/9 (77.8\%) \\
\texttt{CFD} & 7 & 0 & 1 & 0 & 0 & 0 & 3 & 0 & 1 & 1 & 13 & 10/13 (76.9\%) & 10/13 (76.9\%) \\
\texttt{DAR} & 5 & 3 & 0 & 0 & 1 & 0 & 0 & 0 & 1 & 0 & 10 & 10/10 (100\%)  & 7/10 (70.0\%) \\
\texttt{DR2} & 4 & 0 & 1 & 0 & 0 & 0 & 0 & 0 & 1 & 1 & 7  & 4/7 (57.1\%)   & --- \\
\texttt{SOR} & 0 & 0 & 1 & 0 & 1 & 0 & 0 & 0 & 1 & 2 & 5  & 4/5 (80.0\%)   & --- \\
\texttt{SWE} & 3 & 0 & 1 & 0 & 0 & 0 & 1 & 0 & 1 & 0 & 6  & 4/6 (66.7\%)   & --- \\
\midrule
Total & 34 & 5 & 7 & 1 & 5 & 1 & 6 & 1 & 8 & 8 & 76 & 59/76 (77.6\%) & 44/58 (75.9\%) \\
\bottomrule
\end{tabular}
\par{\scriptsize\floatnote{} Accuracy is across all four classes and includes invalid controls (\clsNA).}
\end{table}

\begin{table}[!htbp]
\centering
\caption{Predicted and observed classes for 76 candidate MRs.}
\label{tab:catalog}
\tiny
\setlength{\tabcolsep}{2.2pt}
\begin{tabular}{@{}llllll@{\hspace{10pt}}llllll@{}}
\toprule
Prog & MR & Meta & Rule & \texttt{fp64} & \texttt{fp32} & Prog & MR & Meta & Rule & \texttt{fp64} & \texttt{fp32} \\
\midrule
\texttt{ADV} & \texttt{shift} & \textsf{EQV} & \textsf{R1} & \clsB/\clsB & \clsB/\clsB & \texttt{CFD} & \texttt{rho\_p\_doc} & \textsf{EQV} & \texttt{-} & \clsX/\clsX & \clsX/\clsX \\
\texttt{ADV} & \texttt{reflect} & \textsf{EQV} & \textsf{R1} & \clsR/\clsR & \clsR/\clsR & \texttt{CFD} & \texttt{time\_vel} & \textsf{EQV} & \textsf{R3} & \clsX/\clsR & \clsX/\clsR \\
\texttt{ADV} & \texttt{homog} & \textsf{EQV} & \textsf{R2} & \clsB/\clsB & \clsB/\clsB & \texttt{CFD} & \texttt{len} & \textsf{EQV} & \textsf{R3} & \clsX/\clsD & \clsX/\clsR \\
\texttt{ADV} & \texttt{time\_vel}$^\dagger$ & \textsf{EQV} & \textsf{R3} & \clsX/\clsX & \clsB/\clsB & \texttt{CFD} & \texttt{galilean} & \textsf{EQV} & \textsf{R11} & \clsD/\clsD & \clsD/\clsR \\
\texttt{ADV} & \texttt{len\_vel} & \textsf{EQV} & \textsf{R3} & \clsX/\clsX & \clsB/\clsB & \texttt{CFD} & \texttt{restart} & \textsf{SEM} & \textsf{R5} & \clsR/\clsR & \clsR/\clsR \\
\texttt{ADV} & \texttt{galilean} & \textsf{EQV} & \textsf{R11} & \clsD/\clsD & \clsD/\clsD & \texttt{CFD} & \texttt{mass} & \textsf{INV} & \textsf{R4} & \clsR/\clsR & \clsR/\clsR \\
\texttt{ADV} & \texttt{superpose} & \textsf{LIN} & \textsf{R10} & \clsD/\clsD & \clsD/\clsD & \texttt{CFD} & \texttt{momentum} & \textsf{INV} & \textsf{R4} & \clsR/\clsR & \clsR/\clsR \\
\texttt{ADV} & \texttt{offset} & \textsf{LIN} & \textsf{R1} & \clsR/\clsR & \clsR/\clsR & \texttt{CFD} & \texttt{energy} & \textsf{INV} & \textsf{R4} & \clsR/\clsD & \clsR/\clsR \\
\texttt{ADV} & \texttt{restart} & \textsf{SEM} & \textsf{R5} & \clsR/\clsB & \clsR/\clsB & \texttt{CFD} & \texttt{refine} & \textsf{LIM} & \textsf{R8} & \clsD/\clsD & \clsD/\clsD \\
\texttt{ADV} & \texttt{reverse} & \textsf{REV} & \textsf{R10} & \clsD/\clsD & \clsD/\clsD & \texttt{CFD} & \texttt{naive\_vel} & \clsNA & \texttt{-} & \clsX/\clsX & \clsX/\clsX \\
\texttt{ADV} & \texttt{adjoint} & \textsf{ADJ} & \textsf{R10} & \clsD/\clsD & \clsD/\clsR & \texttt{DAR} & \texttt{reflect} & \textsf{EQV} & \textsf{R1} & \clsR/\clsR & \clsR/\clsR \\
\texttt{ADV} & \texttt{order} & \textsf{ORD} & \textsf{R10} & \clsD/\clsD & \clsD/\clsR & \texttt{DAR} & \texttt{transpose} & \textsf{EQV} & \textsf{R1} & \clsR/\clsR & \clsR/\clsR \\
\texttt{ADV} & \texttt{mass} & \textsf{INV} & \textsf{R4} & \clsR/\clsR & \clsR/\clsR & \texttt{DAR} & \texttt{coef\_source} & \textsf{EQV} & \textsf{R7} & \clsX/\clsX & \clsX/\clsR \\
\texttt{ADV} & \texttt{domain} & \textsf{DEP} & \textsf{R8} & \clsD/\clsD & \clsD/\clsR & \texttt{DAR} & \texttt{coef\_source\_time} & \textsf{EQV} & \textsf{R3} & \clsX/\clsX & \clsB/\clsB \\
\texttt{ADV} & \texttt{refine} & \textsf{LIM} & \textsf{R8} & \clsD/\clsD & \clsD/\clsD & \texttt{DAR} & \texttt{linear\_beta} & \textsf{LIN} & \textsf{R2} & \clsB/\clsB & \clsB/\clsB \\
\texttt{BUR} & \texttt{shift} & \textsf{EQV} & \textsf{R1} & \clsB/\clsB & \clsB/\clsB & \texttt{DAR} & \texttt{linear\_beta\_same\_u0} & \textsf{LIN} & \textsf{R7} & \clsX/\clsX & \clsX/\clsD \\
\texttt{BUR} & \texttt{reflect} & \textsf{EQV} & \textsf{R1} & \clsR/\clsB & \clsR/\clsB & \texttt{DAR} & \texttt{init\_indep} & \textsf{EQV} & \textsf{R7} & \clsX/\clsX & \clsX/\clsD \\
\texttt{BUR} & \texttt{time\_vel}$^\dagger$ & \textsf{EQV} & \textsf{R3} & \clsX/\clsR & \clsB/\clsB & \texttt{DAR} & \texttt{superpose\_src} & \textsf{LIN} & \textsf{R1} & \clsR/\clsR & \clsR/\clsR \\
\texttt{BUR} & \texttt{len\_vel} & \textsf{EQV} & \textsf{R3} & \clsX/\clsR & \clsB/\clsB & \texttt{DAR} & \texttt{order} & \textsf{ORD} & \textsf{R9} & \clsB/\clsB & \clsB/\clsB \\
\texttt{BUR} & \texttt{galilean} & \textsf{EQV} & \textsf{R11} & \clsD/\clsD & \clsD/\clsD & \texttt{DAR} & \texttt{refine} & \textsf{LIM} & \textsf{R8} & \clsD/\clsD & \clsD/\clsD \\
\texttt{BUR} & \texttt{restart} & \textsf{SEM} & \textsf{R5} & \clsR/\clsR & \clsR/\clsR & \texttt{DR2} & \texttt{reflect} & \textsf{EQV} & \textsf{R6} & \clsR/\clsX & --- \\
\texttt{BUR} & \texttt{order} & \textsf{ORD} & \textsf{R10} & \clsD/\clsB & \clsD/\clsB & \texttt{DR2} & \texttt{transpose} & \textsf{EQV} & \textsf{R6} & \clsR/\clsX & --- \\
\texttt{BUR} & \texttt{mass} & \textsf{INV} & \textsf{R4} & \clsR/\clsR & \clsR/\clsR & \texttt{DR2} & \texttt{odd} & \textsf{EQV} & \textsf{R1} & \clsB/\clsX & --- \\
\texttt{BUR} & \texttt{refine} & \textsf{LIM} & \textsf{R8} & \clsD/\clsD & \clsD/\clsD & \texttt{DR2} & \texttt{len\_diff} & \textsf{EQV} & \textsf{R2} & \clsB/\clsB & --- \\
\texttt{BUR} & \texttt{naive\_homog} & \clsNA & \texttt{-} & \clsX/\clsX & \clsX/\clsX & \texttt{DR2} & \texttt{restart} & \textsf{SEM} & \textsf{R5} & \clsX/\clsX & --- \\
\texttt{BUR} & \texttt{naive\_superpose} & \clsNA & \texttt{-} & \clsX/\clsX & \clsX/\clsX & \texttt{DR2} & \texttt{refine} & \textsf{LIM} & \textsf{R8} & \clsD/\clsD & --- \\
\texttt{RD} & \texttt{shift} & \textsf{EQV} & \textsf{R1} & \clsB/\clsB & \clsB/\clsB & \texttt{DR2} & \texttt{naive\_time} & \clsNA & \texttt{-} & \clsX/\clsX & --- \\
\texttt{RD} & \texttt{reflect} & \textsf{EQV} & \textsf{R1} & \clsR/\clsB & \clsR/\clsB & \texttt{SOR} & \texttt{restart} & \textsf{SEM} & \textsf{R5} & \clsX/\clsX & --- \\
\texttt{RD} & \texttt{time\_rate} & \textsf{EQV} & \textsf{R3} & \clsX/\clsR & \clsB/\clsB & \texttt{SOR} & \texttt{order} & \textsf{ORD} & \textsf{R9} & \clsB/\clsX & --- \\
\texttt{RD} & \texttt{len\_diff} & \textsf{EQV} & \textsf{R3} & \clsX/\clsR & \clsB/\clsB & \texttt{SOR} & \texttt{refine} & \textsf{LIM} & \textsf{R8} & \clsD/\clsD & --- \\
\texttt{RD} & \texttt{restart} & \textsf{SEM} & \textsf{R5} & \clsR/\clsR & \clsR/\clsR & \texttt{SOR} & \texttt{naive\_len} & \clsNA & \texttt{-} & \clsX/\clsX & --- \\
\texttt{RD} & \texttt{order} & \textsf{ORD} & \textsf{R9} & \clsB/\clsB & \clsB/\clsB & \texttt{SOR} & \texttt{naive\_time} & \clsNA & \texttt{-} & \clsX/\clsX & --- \\
\texttt{RD} & \texttt{refine} & \textsf{LIM} & \textsf{R8} & \clsD/\clsD & \clsD/\clsX & \texttt{SWE} & \texttt{reflect} & \textsf{EQV} & \textsf{R1} & \clsR/\clsR & --- \\
\texttt{RD} & \texttt{naive\_homog} & \clsNA & \texttt{-} & \clsX/\clsX & \clsX/\clsX & \texttt{SWE} & \texttt{transpose} & \textsf{EQV} & \textsf{R1} & \clsR/\clsD & --- \\
\texttt{RD} & \texttt{naive\_mass} & \clsNA & \texttt{-} & \clsX/\clsX & \clsX/\clsX & \texttt{SWE} & \texttt{grav\_time} & \textsf{EQV} & \textsf{R3} & \clsD/\clsD & --- \\
\texttt{CFD} & \texttt{shift} & \textsf{EQV} & \textsf{R1} & \clsB/\clsB & \clsB/\clsB & \texttt{SWE} & \texttt{restart} & \textsf{SEM} & \textsf{R5} & \clsD/\clsD & --- \\
\texttt{CFD} & \texttt{reflect} & \textsf{EQV} & \textsf{R1} & \clsR/\clsR & \clsR/\clsR & \texttt{SWE} & \texttt{mass} & \textsf{INV} & \textsf{R4} & \clsR/\clsX & --- \\
\texttt{CFD} & \texttt{rho\_p\_code} & \textsf{EQV} & \textsf{R2} & \clsB/\clsB & \clsB/\clsB & \texttt{SWE} & \texttt{refine} & \textsf{LIM} & \textsf{R8} & \clsD/\clsD & --- \\
\bottomrule
\multicolumn{12}{@{}l}{\floatnote{} $^\dagger$Tagged \texttt{prior=true} in \texttt{protocol.json} (Section~\ref{sec:design}). Entries show Pred/Obs; \texttt{---} marks backends supporting \texttt{fp64} only.}
\end{tabular}
\end{table}

\begin{table}[!htbp]
\centering
\caption{Confusion matrices: \texttt{fp64} (left, $\kappa=0.70$) and \texttt{fp32} (right, $\kappa=0.67$).}
\label{tab:confusion}
\scriptsize
\begin{tabular}{@{}lrrrrr@{\hspace{18pt}}lrrrrr@{}}
\toprule

Pred $\backslash$ Obs & \clsB & \clsR & \clsD & \clsX & Sum & Pred $\backslash$ Obs & \clsB & \clsR & \clsD & \clsX & Sum \\
\midrule
\clsB & \textbf{10} & 0 & 0 & 2 & 12 & \clsB & \textbf{16} & 0 & 0 & 0 & 16 \\
\clsR & 3 & \textbf{14} & 2 & 3 & 22 & \clsR & 3 & \textbf{14} & 0 & 0 & 17 \\
\clsD & 1 & 0 & \textbf{18} & 0 & 19 & \clsD & 1 & 4 & \textbf{8} & 1 & 14 \\
\clsX & 0 & 5 & 1 & \textbf{17} & 23 & \clsX & 0 & 3 & 2 & \textbf{6} & 11 \\
\midrule
Sum   & 14 & 19 & 21 & 22 & 76 & Sum   & 20 & 21 & 10 & 7 & 58 \\
\bottomrule
\end{tabular}
\par
\caption{The 11 prediction rules specified before the experiments.}
\label{tab:verbatim_rules}
\tiny
\setlength{\tabcolsep}{3pt}
\begin{tabular}{@{}lp{12.8cm}@{}}
\toprule
Rule & Original wording (translated from the protocol) \\
\midrule
\textsf{R1} & Permutation equivariance: transforms only permuting grid points or variables with identical per-cell expressions preserve bitwise; if permutation alters operation order (FMA contraction, left-associative sums, branch ties), drops to roundoff. \\
\textsf{R2} & Dyadic scaling where all operations are homogeneous of matching degree: bitwise preserved. \\
\textsf{R3}$^*$ & Dimensionful absolute constants (guards, thresholds, floors, \texttt{atol}, initial step size): broken if transform alters relative magnitude; absorbed bitwise if constant $< \tfrac{1}{2}$ unit in the last place ($\mathrm{ulp}$) of addend. \emph{Clarification: \clsD{} for \texttt{SWE/grav\_time} (unscaled first step).} \\
\textsf{R4} & Conservative flux-form update on periodic boundaries: conserved integral difference holds to roundoff; non-conservative sources or triggered floors break it. \\
\textsf{R5}$^*$ & Save truncation and accumulated clock keep restart at roundoff; adaptive step libraries (default tolerance) give tolerance-level restart residuals. \emph{Clarification: \clsD{} for \texttt{SWE/restart}.} \\
\textsf{R6}$^*$ & Norm error estimation in adaptive step libraries: grid permutations hold to roundoff; scaling \texttt{atol} breaks the relation. \emph{Corrected after execution: Norm error control in adaptive step libraries: grid permutations hold to roundoff while an explicit method's accepted steps stay within its linear stability region; beyond it, roundoff is amplified and can break the relation. We withdrew the untested \texttt{atol} clause; scores and predictions are unchanged.} \\
\textsf{R7} & Pseudo-time iteration to steady state: relations involving initial state or pseudo-time scale are governed by convergence error and do not shrink with grid refinement. \\
\textsf{R8}$^*$ & Consistent, stable schemes: limit-type relations hold approximately at the scheme's order. \emph{Includes \textsf{DEP} (\texttt{ADV/domain}); precedence $\clsB\prec\clsR\prec\clsD\prec\clsX$.} \\
\textsf{R9} & Monotone update within step-size bound: comparison principle has zero violation. \\
\textsf{R10}$^*$ & Nonlinear limiters (homogeneous, odd): preserve homogeneity and reflection; superposition and adjoint hold only approximately; comparison principle may fail. \emph{Also time reversal (\texttt{ADV/reverse}).} \\
\textsf{R11} & $|u|$-dependent numerical viscosity: Galilean transform holds only approximately. \\
\bottomrule
\end{tabular}
\par{\tiny\floatnote{} \textsf{R1}--\textsf{R11} correspond to protocol IDs 1, 2, 3, 6, 7, 8, 9, 10, 11, 4, 5. $^*$Clarified or corrected (\textsf{R6}) after execution.}
\par
\caption{Residuals and observed orders for the 31 prediction mismatches.}
\label{tab:mispred}
\tiny
\setlength{\tabcolsep}{2.4pt}
\begin{tabular}{@{}lllllllrl@{}}
\toprule
Prec. & Prog & MR & Rule & Pred & Obs & Residual ($N_1$ / $N_2$ / $N_3$) & Order & Cause \\
\midrule
\texttt{fp64} & \texttt{ADV} & \texttt{restart} & \textsf{R5} & \clsR & \clsB & $0$ / $0$ / $0$ & $\infty$ & skipped remainder step \\
\texttt{fp64} & \texttt{BUR} & \texttt{reflect} & \textsf{R1} & \clsR & \clsB & $0$ / $0$ / $0$ & $\infty$ & exact under reflection \\
\texttt{fp64} & \texttt{BUR} & \texttt{time\_vel} & \textsf{R3} & \clsX & \clsR & $9.01\text{e-}12$ / $2.77\text{e-}12$ / $9.13\text{e-}13$ & $1.13$ & guard effect below $\tauround$ \\
\texttt{fp64} & \texttt{BUR} & \texttt{len\_vel} & \textsf{R3} & \clsX & \clsR & $9.01\text{e-}12$ / $2.77\text{e-}12$ / $9.13\text{e-}13$ & $1.13$ & guard effect below $\tauround$ \\
\texttt{fp64} & \texttt{BUR} & \texttt{order} & \textsf{R10} & \clsD & \clsB & $0$ / $0$ / $0$ & $\infty$ & viscosity prevents overshoot \\
\texttt{fp64} & \texttt{RD}  & \texttt{reflect} & \textsf{R1} & \clsR & \clsB & $0$ / $0$ / $0$ & $\infty$ & exact under reflection \\
\texttt{fp64} & \texttt{RD}  & \texttt{time\_rate} & \textsf{R3} & \clsX & \clsR & $1.86\text{e-}14$ / $6.88\text{e-}14$ / $4.07\text{e-}13$ & $-2.60$ & guard effect below $\tauround$ \\
\texttt{fp64} & \texttt{RD}  & \texttt{len\_diff} & \textsf{R3} & \clsX & \clsR & $1.04\text{e-}14$ / $1.02\text{e-}13$ / $2.64\text{e-}13$ & $-1.40$ & guard effect below $\tauround$ \\
\texttt{fp64} & \texttt{CFD} & \texttt{time\_vel} & \textsf{R3} & \clsX & \clsR & $3.14\text{e-}13$ / $1.20\text{e-}13$ / $4.87\text{e-}14$ & $1.21$ & guard effect below $\tauround$ \\
\texttt{fp64} & \texttt{CFD} & \texttt{len} & \textsf{R3} & \clsX & \clsD & $4.53\text{e-}07$ / $1.21\text{e-}07$ / $3.11\text{e-}08$ & $1.91$ & ghost-cell defect; guard \\
\texttt{fp64} & \texttt{CFD} & \texttt{energy} & \textsf{R4} & \clsR & \clsD & $2.18\text{e-}08$ / $5.82\text{e-}09$ / $1.49\text{e-}09$ & $1.91$ & ghost-cell defect \\
\texttt{fp64} & \texttt{DR2} & \texttt{reflect} & \textsf{R6} & \clsR & \clsX & $1.60\text{e-}15$ / $2.13\text{e-}08$ / $1.26\text{e-}04$ & $-12.32$ & unstable \texttt{RK45} steps \\
\texttt{fp64} & \texttt{DR2} & \texttt{transpose} & \textsf{R6} & \clsR & \clsX & $1.95\text{e-}15$ / $2.31\text{e-}08$ / $1.53\text{e-}04$ & $-12.32$ & unstable \texttt{RK45} steps \\
\texttt{fp64} & \texttt{DR2} & \texttt{odd} & \textsf{R1} & \clsB & \clsX & $4.01\text{e-}17$ / $1.60\text{e-}10$ / $9.48\text{e-}10$ & $-3.46$ & power function not odd \\
\texttt{fp64} & \texttt{SOR} & \texttt{order} & \textsf{R9} & \clsB & \clsX & $0$ / $0$ / $5.25\text{e-}05$ & $-\infty$ & unstable \texttt{RK45} steps \\
\texttt{fp64} & \texttt{SWE} & \texttt{transpose} & \textsf{R1} & \clsR & \clsD & $4.71\text{e-}04$ / $2.28\text{e-}04$ / $1.13\text{e-}04$ & $0.96$ & split sweeps \\
\texttt{fp64} & \texttt{SWE} & \texttt{mass} & \textsf{R4} & \clsR & \clsX & $6.02\text{e-}08$ / $4.10\text{e-}08$ / $4.23\text{e-}08$ & $-0.10$ & input tail at outflow \\
\midrule
\texttt{fp32} & \texttt{ADV} & \texttt{restart} & \textsf{R5} & \clsR & \clsB & $0$ / $0$ / $0$ & $\infty$ & exact dyadic steps \\
\texttt{fp32} & \texttt{ADV} & \texttt{adjoint} & \textsf{R10} & \clsD & \clsR & $1.42\text{e-}06$ / $6.95\text{e-}07$ / $1.45\text{e-}07$ & $2.35$ & discretization error below $\tauround$ \\
\texttt{fp32} & \texttt{ADV} & \texttt{order} & \textsf{R10} & \clsD & \clsR & $4.43\text{e-}05$ / $2.87\text{e-}05$ / $7.04\text{e-}06$ & $2.02$ & discretization error below $\tauround$ \\
\texttt{fp32} & \texttt{ADV} & \texttt{domain} & \textsf{R8} & \clsD & \clsR & $1.06\text{e-}07$ / $1.20\text{e-}07$ / $7.34\text{e-}08$ & $-\infty$ & leakage below roundoff \\
\texttt{fp32} & \texttt{BUR} & \texttt{reflect} & \textsf{R1} & \clsR & \clsB & $0$ / $0$ / $0$ & $\infty$ & exact under reflection \\
\texttt{fp32} & \texttt{BUR} & \texttt{order} & \textsf{R10} & \clsD & \clsB & $0$ / $0$ / $0$ & $\infty$ & viscosity prevents overshoot \\
\texttt{fp32} & \texttt{RD}  & \texttt{reflect} & \textsf{R1} & \clsR & \clsB & $0$ / $0$ / $0$ & $\infty$ & exact under reflection \\
\texttt{fp32} & \texttt{RD}  & \texttt{refine} & \textsf{R8} & \clsD & \clsX & $3.16\text{e-}04$ / $7.78\text{e-}05$ / $8.82\text{e-}05$ & $-0.18$ & accumulated roundoff \\
\texttt{fp32} & \texttt{CFD} & \texttt{time\_vel} & \textsf{R3} & \clsX & \clsR & $0$ / $1.73\text{e-}07$ / $2.67\text{e-}07$ & $-2.03$ & guard effect below $\tauround$ \\
\texttt{fp32} & \texttt{CFD} & \texttt{len} & \textsf{R3} & \clsX & \clsR & $5.54\text{e-}07$ / $2.08\text{e-}07$ / $3.09\text{e-}07$ & $-0.58$ & ghost-cell defect; guard \\
\texttt{fp32} & \texttt{CFD} & \texttt{galilean} & \textsf{R11} & \clsD & \clsR & $5.08\text{e-}05$ / $1.36\text{e-}05$ / $4.52\text{e-}06$ & $1.59$ & discretization error below $\tauround$ \\
\texttt{fp32} & \texttt{DAR} & \texttt{coef\_source} & \textsf{R7} & \clsX & \clsR & $3.89\text{e-}07$ / $2.58\text{e-}07$ / $2.78\text{e-}07$ & $\infty$ & stalled updates \\
\texttt{fp32} & \texttt{DAR} & \texttt{linear\_beta\_same\_u0} & \textsf{R7} & \clsX & \clsD & $6.66\text{e-}05$ / $2.13\text{e-}04$ / $7.42\text{e-}04$ & $\infty$ & stalled updates; $0/0$ \\
\texttt{fp32} & \texttt{DAR} & \texttt{init\_indep} & \textsf{R7} & \clsX & \clsD & $7.43\text{e-}05$ / $3.00\text{e-}04$ / $1.20\text{e-}03$ & $\infty$ & stalled updates; $0/0$ \\
\bottomrule
\end{tabular}
\par{\tiny\floatnote{} 17 mismatches in \texttt{fp64} and 14 in \texttt{fp32}. Residuals are maxima over seeds per grid; order is the median across seeds ($+\infty$ for a zero finest-grid residual, including $0/0$).}
\end{table}

\end{document}